\documentclass[reprint,amsmath,amssymb,aps,prd,floatfix]{revtex4-2}
\newcommand{\eq}[1]{Eq.~(\ref{#1})}
\usepackage{graphicx}
\usepackage{dcolumn}
\usepackage{bm}
\usepackage{float}
\usepackage{hyperref}
\usepackage{xcolor}
\usepackage{tikz}
\usepackage{caption}
\usepackage[normalem]{ulem}

\usepackage{graphics,setspace,epsfig,color}

\usepackage{amsmath}
\usepackage{amsfonts}
\usepackage{amssymb}
\usepackage{amscd}
\usepackage{braket}
\usepackage{bm}
\usepackage{multirow}
\usepackage{booktabs}
\usepackage{physics}
\usepackage{stackrel}
\usepackage{tcolorbox}
\usepackage{epsf}
\usepackage{amsmath}
\usepackage{amsfonts}
\usepackage[utf8]{inputenc}
\usepackage{microtype}
\usepackage{amssymb}
\usepackage{braket} 
\usepackage{bbm}
\usepackage{bm}
\usepackage{mathtools}
\usepackage{slashed}

\usepackage{subcaption}

\definecolor{myblue}  {rgb}{0.207031, 0.28125, 0.378906}
\definecolor{myred}  {rgb}{0.367188, 0.09375, 0.0742188}
\definecolor{mybeige}  {rgb}{0.96875, 0.957031, 0.933594}
\definecolor{mygreen}  {rgb}{0.746094, 0.773438, 0.28125}
\definecolor{mysepia}  {rgb}{0.421875, 0.257813, 0.109375}

\newcommand{\beq}{\begin{equation}}
\newcommand{\eeq}{\end{equation}}
\newcommand{\bea}{\begin{eqnarray}}
\newcommand{\eea}{\end{eqnarray}}

\newcommand{\fig}[1]{Fig.~\ref{#1}}
\newcommand{\tab}[1]{Table~\ref{#1}}
\newcommand{\sect}[1]{section~\ref{#1}}
\newcommand{\app}[1]{Appendix~\ref{#1}}

\newcommand{\av}[1]{\mathinner{\langle #1 \rangle}}

\hypersetup{
    colorlinks,
    linkcolor={red!50!black},
    citecolor={blue!50!black},
    urlcolor={blue!80!black}
}

\begin{document}

\title{Neural Wavefunctions in Quantum Field Theory II: Spontaneous Symmetry Breaking}
\author{Paulo F. Bedaque}
\author{Hersh Kumar}
\author{Suryansh Rajawat}
\author{Gregory W. Ridgway}
\affiliation{Department of Physics, University of Maryland, College Park, MD 20742, U.S.A.}
\date{\today}

\begin{abstract}
    We use Variational Monte Carlo with Neural Quantum States (NQS)
    to study real scalar $\phi^4$ theory in $1+1$ dimensions with a lattice regulator
    and take its continuum limit.
    In the continuum limit, divergent short-wavelength contributions to the energy eclipse
    long-wavelength contributions, which is one of the key challenges of
    the variational method in continuum quantum field theories.
    We overcome this obstacle by developing a coarse-graining procedure for the NQS
    that enables more efficient optimization of the variational wavefunction at long wavelengths.
    With this new ansatz, we are able to compute continuum observables in the symmetric and broken
    phases, locate the continuum critical point separating the two phases, and determine critical exponents.
\end{abstract}
\maketitle

\section{Introduction}
\label{sec:intro}
Non-perturbative methods are essential to the study of a wide range of phenomena,
like the structure of nuclei, the behavior of strongly correlated electrons,
and the emergence of exotic phases of quantum matter.
The variational method is a particularly appealing non-perturbative method that has produced
striking successes across nuclear \cite{Carlson_QMC_for_nuclear},
electronic \cite{Foulkes_QMC_solids}, and condensed-matter \cite{Carleo_2017} systems.
However, its reach is often limited by the need to hand-craft trial wavefunctions,
with results constrained by the physical properties built into the ansatz.
Universal function approximators like Neural Quantum States (NQS)~\cite{Carleo_2017} lift this constraint
and, with the aid of modern hardware and automatic differentiation, have produced
state-of-the-art results for
nuclear ground states \cite{Adams_2021, lovato2022, gnech2023, fore2022},
quantum spin systems \cite{Chen_2024, Viteritti_2023, Rende_2024},
molecular electronic structure \cite{ferminet, paulinet, psiformer, Choo_2020},
and lattice gauge theories \cite{Luo_2021, luo2022, Luo_2023, Apte_2024, spriggs_2025}.

Nearly all of this progress concerns lattice models or non-relativistic few-body systems,
with continuum field theory addressed only in the non-relativistic setting \cite{field_theory_variational}.
Relativistic continuum quantum field theory remains relatively unexplored because it presents unique challenges.
Energy minimization is achieved primarily by optimizing the ultraviolet (UV) modes, which dominate the energy.
As a result, the infrared (IR) modes, which dominate renormalized observables, end up poorly trained.
Feynman identified this problem long ago~\cite{Feynman_doubts}, and we call it the UV curse.
Our motivation for confronting these challenges is that the Hamiltonian formulation reaches physics
that the Euclidean formulation cannot.
A variational calculation does not need to sample a Boltzmann weight $e^{-S}$,
so it is not obstructed by the sign problem that afflicts lattice Monte Carlo at finite chemical potential.
It also gives access to real-time dynamics \cite{Carleo_2012_tvmc, knuttel2026neuralquantumstatesscalar}.

In the first paper of this series \cite{paper1}, we showed that Variational Monte Carlo (VMC)
\cite{BeccaSorella2017} with an NQS ansatz can reach the continuum limit of an asymptotically free theory.
Here we turn to a second hallmark of non-perturbative physics, spontaneous symmetry breaking (SSB),
and map the zero-temperature phase diagram of continuum $\phi^4$ theory in one spatial dimension.
Previous studies have examined $\phi^4$ theory,
but they have only considered the free theory~\cite{free_theory_VMC, field_theory_variational},
compared against perturbative results~\cite{rovira2024variational},
or been restricted to small systems in the symmetric phase~\cite{knuttel2026neuralquantumstatesscalar}.
Moreover, some of these studies focus on ground state energies rather than long-distance observables.
Here we compute fully non-perturbative results for a variety of observables
in the infinite-volume and continuum limits throughout the phase diagram.
Through improvements to our sampling algorithms, training algorithms, and ans\"atze,
we are able to study large lattices with long correlation lengths at any point in this theory's phase diagram.

\section{\texorpdfstring{$\phi^4$}{phi4} Theory}
\label{sec:phi4}

The continuum Hamiltonian of real scalar $\phi^4$ theory in one spatial dimension is
\beq
    \hat H = \int dx \left[ \frac{1}{2} \hat{\pi}(x)^2
    + \frac{c^2}{2}\left(\frac{\partial \hat{\phi}(x)}{\partial x}\right)^2
    + \mathcal{V}\left(\hat{\phi}(x)\right) \right]
\label{eq:hamiltonian}
\eeq
where $c$ is the speed of light, $\hat{\phi}$ and $\hat{\pi}$ obey canonical commutation relations
$[\hat{\phi}(x), \hat{\pi}(y)] = i \hbar \delta(x-y)$, and the local potential density is
\beq
    \mathcal{V}\left(\hat{\phi}(x)\right) = \frac{1}{2} m^2 \hat{\phi}(x)^2 + \lambda \hat{\phi}(x)^4 \, .
\label{eq:local_potential}
\eeq
Applying a lattice regulator with lattice spacing $a$ makes this theory well-defined and amenable
to numerical calculations.
The system now has $N$ lattice sites, linear extent $L = N a$, and lattice commutation
relations $[\hat \phi_x, \hat \pi_y] = i \hbar \, \delta_{xy}/a$.
We employ periodic boundary conditions $\phi_N = \phi_0$.
In the field basis, we have $\ket{\phi} \equiv \ket{\phi_0 \dots \phi_{N-1}}$,
$\hat \phi_x \ket{\phi} = \phi_x \ket{\phi}$,
$\hat\pi_x \ket{\phi} = \frac{i\hbar}{a} \frac{\partial}{\partial\phi_x} \ket{\phi}$,
and Hamiltonian
\begin{equation}
    a\, H = \sum_{x=0}^{N-1} \left[ -\frac{\hbar^2}{2} \left(\frac{\partial}{\partial \phi_x}\right)^2
    + a \, V(\phi_x, \phi_{x+1}) \right]
\label{eq:lattice_hamiltonian}
\end{equation}
with potential
\beq
    a \, V(\phi_x, \phi_{x+1}) = \frac{c^2}{2} (\phi_{x+1} - \phi_{x})^2 +  a^2 \mathcal{V}(\phi_x) \, .
\label{eq:full_potential}
\eeq

The lattice regulator breaks continuous translation and Lorentz boost symmetries, and
the Hamiltonian formulation creates an asymmetry between space and time.
In general, such a regulator renormalizes the speed of light and full
Poincar\'e symmetry is restored by carefully adjusting the relative normalizations of the
kinetic and gradient terms while taking the continuum limit.
However, in $1+1$ dimensions the quartic coupling $\lambda$ has mass dimension two,
making this theory super-renormalizable.
The only divergent graph is the momentum-independent tadpole,
so the speed of light gets no divergent renormalization and needs no tuning~\cite{Glimm:1987ng}.
The leading-order $\order{\lambda a^2}$ corrections to the speed of light therefore vanish
automatically in the continuum limit without the special tuning needed in
$3+1$ dimensional theories~\cite{Hasenfratz:1981tw}.
We can use natural units and set $\hbar=c=1$, with the understanding that the relativistic
dispersion relation will only hold up to $\order{a^2}$ corrections.
We also use lattice units and measure all dimensionful quantities in units of $a$ and set $a=1$.

\begin{figure}[t]
  \centering
  \includegraphics[width=0.95\linewidth]{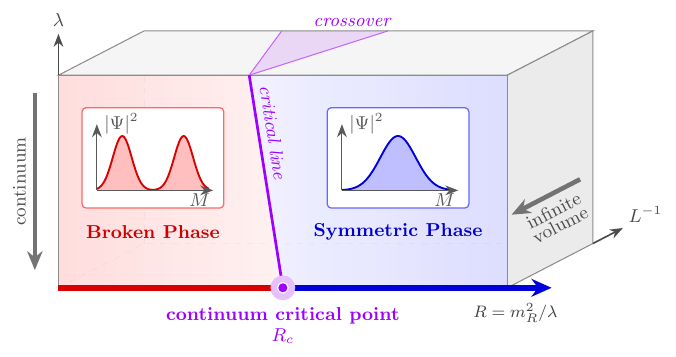}
  \caption{
    Sketch of the $\phi^4$ theory phase diagram at zero temperature.
    In the continuum and infinite-volume limits there is one remaining free parameter,
    $R$.
    The critical point $R_c$ separates the symmetric phase from the broken phase.
  }
  \label{fig:phi4_diagram}
\end{figure}

Stability of the vacuum requires $\lambda = 0$ and $m^2 > 0$, or $\lambda > 0$ and $m^2$ unrestricted.
When $m^2$ is sufficiently negative the theory's $\phi \to -\phi$ symmetry is spontaneously broken
as depicted in \fig{fig:phi4_diagram}.
Because this symmetry is discrete, the Coleman--Mermin--Wagner theorem does not apply and
spontaneous symmetry breaking is possible.
There is a zero-temperature phase transition separating the symmetric and broken phases, which belongs to
the two-dimensional Ising universality class, for which the critical properties are known \cite{difrancesco}.

\subsection*{The Continuum Limit}
\label{sec:continuum}
To remove the lattice regulator and compute continuum observables, we must take the continuum limit
of the lattice theory.
The continuum limit is well-defined for $1+1$D $\phi^4$ theory~\cite{Glimm:1987ng}
and has been studied on the Euclidean lattice~\cite{Loinaz_1998}
and in the Hamiltonian formulation using the density matrix renormalization group~\cite{Sugihara_2004}.
We will now describe a renormalization procedure
that allows us to take the continuum limit at any point in the phase diagram.
The free theory is a degenerate case, so we describe its continuum limit separately.
Were we to restore powers of $a$, we would see that all observables depend on the dimensionless ratios $N = L/a$ and $a\,m$.
By holding the physical length $L$ and the physical mass $m$ fixed, which leaves the combination $\ell = m L$ fixed,
we can take the continuum limit by sending $a \to 0$.
Since we are using units where $a=1$, this procedure corresponds to sending $m \to 0$ with $\ell$ fixed.
The mass $m$ sets the renormalization scale in lattice units, and $\ell$ determines which line of constant physics
the system is on.

When $\lambda \neq 0$ there is a new mass scale, $\sqrt \lambda$, and a new parameter that requires an independent renormalization condition.
The mass receives log-divergent corrections in the presence of interactions,
so we find it simpler to use $\sqrt \lambda$ to set the scale.
Analogously to the free case, our first renormalization condition is to hold
\beq
    \ell = N\sqrt{\lambda}
\eeq
fixed, where we have swapped out $m$ for $\sqrt \lambda$ in our previous definition of $\ell$.
Increasing $\ell$ increases the system's extent in physical units, so we take $\ell \to \infty$ to take the infinite-volume limit.
Before writing the second condition, we must address the theory's UV divergences.
All UV divergences are generated by the zero-distance free theory correlator $K_{xx} = \av{\hat \phi_x^2}_{\text{free}}$
and can be absorbed by a mass counterterm~\cite{Chang:1976ek}.
The divergent part of $K_{xx}$ is the same for any value of $x$ or $N$, so we take $x=0$ and $N \to \infty$, and calculate the infinite-volume tadpole integral
\beq
    K_{00}(\mu,N\to\infty) = \int_{-\pi}^{\pi}\frac{dq}{2\pi}\,
    \frac{1}{2\sqrt{\mu^2 + 4\sin^2(q/2)}} \, ,
\label{eq:tadpole_integral}
\eeq
with $\mu$ an arbitrary mass scale that we must send to zero.
As $\mu \to 0$ the integral
diverges logarithmically, $K_{00}(\mu,N\to\infty) = \log(8/\mu)/2\pi + \order{\mu^2}$.
The theory's UV divergences can be absorbed in a renormalized mass
\beq
    m_R^2(\mu) = m^2 + 12\lambda\, K_{00}(\mu, N\to \infty) \, .
\label{eq:counterterm}
\eeq
For the second renormalization condition we set the arbitrary mass scale to $\mu = \sqrt{\lambda}$ and hold fixed
\beq
    R = \frac{m_R^2(\sqrt\lambda)}{\lambda} \, .
\eeq
Taken together, our two renormalization conditions are
\begin{align}
    \frac{d R}{d\lambda} = 0 \, ,
    \qquad \frac{d \ell}{d\lambda}  = 0 \, .
\end{align}
These trajectories can be written in closed form. Starting from a reference
lattice with $N_0$ sites and couplings $m_0$ and $\lambda_0$,
we can flow to a lattice with $N$ sites while holding our two renormalization conditions fixed using
\begin{align}
    \lambda(N) &= \left(\frac{N_0}{N}\right)^{2}\lambda_0 \, , \nonumber \\
    m^2(N) &= \lambda(N)\left[\,R_0
        - 12\, K_{00}\!\left(\sqrt{\lambda(N)}\right)\right] ,
\label{eq:trajectory}
\end{align}
with $R_0 = m^2_0/\lambda_0 + 12\, K_{00}(\sqrt{\lambda_0})$.

To take the continuum limit, we measure observables at multiple points along one of these trajectories.
We fit each observable $O$ to a polynomial of the form
\beq
    O(\lambda) = O_{\text{cont.}} + c_1 \lambda + c_2 \lambda\ln \lambda + c_3 \lambda^2
    \label{eq:continuum_polynomial}
\eeq
and evaluate it at $\lambda = 0$, which picks out the constant term.

\subsection*{Spontaneous Symmetry Breaking and Observables}
\label{sec:observables}

At zero temperature
SSB occurs when the Hamiltonian of a system has a symmetry that is not shared by any single ground state.
Instead, there is a degenerate set of ground states that transform into each other under this symmetry.
Due to finite-volume effects, this is not a straightforward phenomenon to study on the lattice.

As defined, there is no SSB at finite $N$.
This system's broken symmetry is its intrinsic parity, implemented by the operator
$\hat{P}: \hat{\phi}_x \to -\hat{\phi}_x$.
This operator commutes with the Hamiltonian, so the energy spectrum splits into even and odd sectors
and the ground state sits in the even sector
\footnote{A real Hamiltonian of this form has a nodeless ground state, whereas an odd wavefunction
changes sign under $\phi \to -\phi$ and therefore has a node.}.
In the broken phase of this model, the first excited state sits in the odd sector with a gap that
is exponentially small in $N$.
Only in the limit $N \to \infty$ does the splitting between the lowest energy states in each sector vanish
and any linear combination of the two is a valid ground state.
Therefore, for finite values of $N$, which are the only values we can directly compute,
an accurate variational ground state will eventually resolve the exponentially small
energy gap and converge to the unique, even-parity ground state.
The average magnetization
\begin{equation}
    M = \frac1N \sum_x  \phi_x
\label{eq:magnetization}
\end{equation}
then has vanishing ground state expectation value $\av{M} = 0$ over the entire phase diagram and is
not a good order parameter.
A standard approach is to introduce an explicit symmetry breaking term to the Hamiltonian $\delta \hat{H} = h \,
\hat{M}$ and compute the $h \to 0$ limit from either above or below after taking the thermodynamic
limit \cite{goldenfeld}.
This method is computationally difficult because it requires us to perform yet another limit
on top of the continuum and infinite-volume limits.
Furthermore, we find that imposing exact symmetries improves our ans\"atze significantly
and reduces the required computational cost, so we keep $h=0$.
We will use an even-parity variational ansatz and define observables that do not vanish as the na\"ive magnetization does.

Our next observable, the spatial correlator
\begin{equation}
    C_{xy} = \av{\phi_x \phi_y} - \av{\phi_x} \av{\phi_y} \, ,
\label{eq:spatial_corr}
\end{equation}
has a similar issue.
For every finite value of $N$ the second term vanishes for the exact ground state by parity,
whereas the first term does not.
In the broken phase, the second term fails to subtract off the vacuum expectation value (VEV) $v$, and we have
\begin{equation}
    C_{xy} = v^2 + C_{c,r} \, .
\label{eq:vev2}
\end{equation}
Here $C_{c,r}$ is the connected correlator, which decays with distance $r = |y-x|$ until
$r = L/2$.
Beyond $L/2$ periodic boundary conditions cause the correlator to rise again since $C_{c,r} = C_{c,L-r}$.
When correlations are small compared to the system size and large compared to the lattice spacing,
the connected correlator decays like $C_{c,r} \sim e^{-r/\xi}$, which defines the correlation length $\xi$.
Near the critical point, the correlation length is comparable to or larger than $L$ and the asymptotic form
$C_{c,r}\sim e^{-r/\xi}$ is not reached.
For this reason,
we instead use the second-moment correlation length $\xi_2$~\cite{Hasenbusch_2005}, defined by
\beq
    \xi_2 = \frac{1}{2\sin(\pi/N)}
    \sqrt{\frac{\tilde{C}(0)}{\tilde{C}(k_1)} - 1} \, ,
\label{eq:xi_second_moment}
\eeq
where $k_1 = 2\pi/N$ and the Fourier transformed correlator is
\beq
    \tilde{C}(k) = \frac1N \sum_{x,r} \cos(k r)\, C_{x,x+r} \, .
\label{eq:fourier_correlator}
\eeq
Away from the critical point, $\xi_2$ scales like $\xi$.
At the critical point, $\xi_2/L$ remains finite and carries finite-size scaling information.
In the broken phase, $\tilde C (0)$ becomes dominated by the VEV squared and $\xi_2$ grows with $v$.

The standard susceptibility, $\ell(\av{M^2} - \av{M}^2)$, grows without bound in the broken phase
since the first term grows with the VEV and the second term vanishes by parity.
Instead, we subtract the square of $\av{|M|}$ to define the modified susceptibility
\begin{equation}
    \chi_{|M|} = \ell(\av{M^2} - \av{|M|}^2) \, .
\label{eq:susc}
\end{equation}
Away from the critical point correlations are finite and $\chi_{|M|}$ is of order $\xi$.
Near the critical point correlations are capped by the finite volume and $\chi_{|M|}$ attains a peak
that grows with $\ell$.
Another magnetization-based observable is the Binder cumulant \cite{Binder1, Binder2}
\begin{equation}
    U_4 = 1 - \frac{\av{M^4}}{3\av{M^2}^2} \, .
\label{eq:binder}
\end{equation}
It vanishes for the free theory and approaches $2/3$ deep in the broken phase.

The entanglement entropy is a qualitatively different observable.
Here, we measure it through the R\'enyi entropy
\beq
    S_n(r) = \frac{1}{1-n} \ln \Tr \rho_{A_r}^n \, ,
\label{eq:renyi}
\eeq
where $A_r$ is a contiguous line of $r$ sites, $\{\phi_0, \dots, \phi_{r-1}\}$,
and $\bar A_r = \{\phi_{r}, \dots, \phi_{N-1}\}$ is its complement.
We can measure $S_2$ using our wavefunction with the swap estimator \cite{hastings_swap}.
We draw two independent samples $\phi = (\phi_{A_r}, \phi_{\bar A_r})$
and $\phi' = (\phi'_{A_r}, \phi'_{\bar A_r})$ from
$\abs{\Psi}^2$, exchange their field values in $A_r$, and repeat many times to calculate the expectation value
\beq
    S_2(r) = - \ln \left\langle
    \frac{\Psi(\phi'_{A_r}, \phi_{\bar A_r})\; \Psi(\phi_{A_r}, \phi'_{\bar A_r})}
         {\Psi(\phi)\; \Psi(\phi')}
    \right\rangle \, .
\label{eq:swap}
\eeq
When one of the two regions is smaller than the correlation length, increasing its size will
add more correlated field values across the boundary between $A_r$ and $\bar A_r$ and $S_2$ will grow.
When both regions are larger than the correlation length, only exponentially suppressed correlations
across the boundary are added, so $S_2$ plateaus.
Near the critical point the correlation length is larger than the entire lattice
and the plateau is never reached.

\subsection*{The Free Theory}
\label{sec:free_theory}

The free theory ($\lambda=0$) Hamiltonian is diagonalizable by means of a Discrete Fourier Transform
\begin{alignat}{2}
\label{eq:DFT}
\hat{\phi}_p &= \frac1{\sqrt N} \sum_x \, e^{i p x} \hat{\phi}_x \, ,
&\qquad
\hat{\phi}_x &= \frac1{\sqrt N}\sum_p e^{-i p x} \hat{\phi}_p \, , \nonumber \\
\hat{\pi}_p &= \frac1{\sqrt N}\sum_x \, e^{-i p x} \hat{\pi}_x \, ,
&\qquad
\hat{\pi}_x &= \frac1{\sqrt N}\sum_p e^{i p x} \hat{\pi}_p \, ,
\end{alignat}
with $p = \frac{2\pi n}{N}$ and $n \in \{-N/2, -N/2+1, \dots, N/2-1\}$.
In this momentum basis, the Hamiltonian breaks apart into a sum of harmonic oscillators $\hat{H} = \frac12 \sum_p (\hat\pi_p \hat\pi_{-p} + \omega_p^2 \hat \phi_p \hat\phi_{-p})$
with frequencies
\begin{equation}
    \omega_{p} = \sqrt{m^2 + 4  \sin^2\left(\frac{p}{2}\right)}\, .
\label{eq:frequencies}
\end{equation}
The ground state wavefunction is therefore a factorized product of harmonic oscillator ground state wavefunctions
\begin{align}
    \Psi_{\text{free}}(\phi)
    & = \prod_p \left(\frac{\omega_p}{\pi} \right)^{1/4}e^{-\frac{\omega_p |\phi_p|^2}{2}} \, ,
\label{eq:psi_free}
\end{align}
where we have used $\phi^*_p = \phi_{-p}$ for a real scalar field.
The zero mode is proportional to the sum over all field variables and is simply related to the magnetization,
$\phi_{p=0} = M\sqrt N$. Since the wavefunction factorizes, there is a well-defined wavefunction
for just the magnetization
\begin{align}
    \psi_{\text{free}}(M)
    & = \left( \frac{\ell}{\pi} \right)^{\frac14}e^{-\frac{\ell}2 M^2} \, ,
\label{eq:mag_free}
\end{align}
recalling that $\ell = m \, N$ for the free theory.
The magnetization is distributed according to a normal distribution $|\psi_{\text{free}}(M)|^2$
with zero mean and variance $1/2\ell$.
Since $\ell$ is held fixed when taking the continuum limit, all functions of $M$ have a well-defined
continuum limit in the free theory.
Expectation values of any function of the magnetization are easy to calculate.
The VEV and $U_4$ vanish while
\begin{align}
    \av{M^2} &= \frac{\pi}{2} \av{|M|}^2 = \frac1{2 \ell} \nonumber \\
    \chi_{|M|} &= \frac12 - \frac1\pi \, .
\label{eq:free_susc}
\end{align}

The correlator depends on all modes
\begin{equation}
    K_{xy} = \av{\phi_x \phi_y}_{\text{free}} =  \frac{1}{N} \sum_{p} \frac{e^{i p (x-y)}}{2\omega_{p}} \, ,
\label{eq:free_prop}
\end{equation}
and is a function only of the distance $r=|x-y|$, as required by translation symmetry.
This expression reduces to a Bessel function in the continuum limit
where the exponential decay has correlation length $m^{-1}$.
The Fourier transform of this correlator is particularly simple
\beq
    \tilde C_{\text{free}}(k) = \frac1{2\omega_k} \, .
    \label{eq:fourier_free_correlator}
\eeq

These free theory formulas allow us to understand some of the generic challenges faced by
VMC when applied to continuum field theories.
First, there is the familiar challenge of critical slowing down.
As $m \to 0$ with $m N$ fixed, \eq{eq:psi_free} develops flat directions while maintaining highly curved directions.
The low momentum frequencies $\omega_p = \sqrt{m^2 + p^2 + \dots}$ approach zero while the
high momentum ($p$ near $\pm \pi$) frequencies $\omega_p = \sqrt{m^2 + 4 +  \dots}$ approach $2$.
This parametrically large mode separation leads to critical slowing down~\cite{Sokal1997};
Monte Carlo sampling of an ansatz becomes difficult as it converges closer to the true ground state wavefunction.
While critical slowing down can be solved through the use of specialized sampling algorithms,
the UV curse is more challenging.
The ground state energy is a sum over zero-point energies
\begin{align}
    E_{\text{free}} = \frac12\sum_p \omega_p \, ,
\label{eq:E_free}
\end{align}
which is dominated by the high-momentum modes.
Suppose that we were treating \eq{eq:psi_free} as a variational ansatz with randomly initialized parameters $\omega_p$.
After some amount of optimization the ansatz energy would approach the ground state energy.
If we were to get $\omega_0$ wrong by an $\order{1}$ factor, it would come at a relative cost of
$\omega_0/E_{\text{free}} \sim m / N = \ell / N^2$, where we have used extensivity of the energy, $E_{\text{free}} \sim N$.
At $\ell \sim \order{1}$ and $N=100$ this translates to an $\order{10^{-4}}$ cost.
The variational energy would need to be precise to 4 significant digits
before the zero mode could begin to be optimized.
The low-frequency modes, which are responsible for the long-wavelength physics of the continuum theory,
are the hardest to train.
Each additional spatial dimension makes the scaling worse, $\omega_0/E_{\text{free}} \sim N^{-(d+1)}$,
again by extensivity of the energy.
This is the UV curse.

The central point in this work is that the UV curse can be solved by an appropriate choice of ansatz.
The mistake in the above argument was the choice of variational ansatz.
If instead of optimizing the modes of \eq{eq:psi_free} independently we recognized their shared underlying
structure, we could optimize their shared mass parameter.
We do not have such analytic insight when $\lambda \neq 0$, so our generic
solution is to develop an ansatz that isolates and efficiently optimizes the long-wavelength modes.

\subsection*{The Critical Theory}
\label{sec:fss}
Deep in either phase, the Gaussian wavefunction of \eq{eq:psi_free} can
be systematically corrected with perturbative methods, as described in \app{app:PT}.
We will focus our attention instead on the phase transition region where non-perturbative methods are necessary.
We target four properties of the critical theory: the critical point $R_c$,
the central charge $c=1/2$, the anomalous dimension $\eta=1/4$, and the correlation-length exponent $\nu=1$.
The latter three quantities are universal and come from the 2D Ising universality class \cite{onsager, difrancesco}
while $R_c$ is not and will be compared against other continuum extrapolations from the literature.
A potential point of confusion is the common statement that the continuum limit occurs
at a critical point, for any value of $R$, because the correlation length diverges.
The distinction between the continuum limit at $R \neq R_c$ and $R=R_c$ is that the correlation length
of the former only diverges in lattice units while that of the latter also diverges in physical units.

To determine the central charge, we use the R\'enyi entropy of \eq{eq:renyi} with $n=2$.
At the critical point, $R=R_c$, we have
\beq
    \left.S_2(r)\right|_{R_c} = \frac{c}{4}
    \ln\!\left[\frac{N}{\pi} \sin\!\left(\frac{\pi r}{N}\right)\right]
    + s_0 \, ,
\label{eq:calabrese_cardy}
\eeq
with $s_0$ non-universal \cite{holzhey, calabrese_cardy}.
At $r=N/2$, we determine $c$ by fitting to a logarithm, $S_2(N/2)|_{R_c} = c \ln (N)/4 + \text{const}$.
The central charge also appears in the finite-volume dependence of the energy density
at the critical point
\beq
    \left.\frac{E_0}{N} \right|_{R_c} = \epsilon_\infty - \frac{\pi c\, v_{\text{lat}}}{6 N^2} + \order{N^{-4}} \, ,
\label{eq:casimir}
\eeq
with $v_{\text{lat}}$ the lattice speed of light and $\epsilon_\infty$ a non-universal bulk energy density \cite{blote_cardy_nightingale, affleck_casimir}.
This formula allows us to fit for the combination $c\, v_{\text{lat}}$, which can be used to determine
the lattice speed of light given the previous determination of the central charge.

The anomalous dimension $\eta$ is fixed by the correlator.
At the critical point it is determined up to a non-universal prefactor
\cite{cardy_finite_size, cardy, difrancesco},
\beq
    \left.C(r)\right|_{R_c} = a_0\left[\frac{N}{\pi}\sin\!\left(\frac{\pi r}{N}\right)\right]^{-\eta} \, .
\label{eq:cft_correlator}
\eeq
At $r=N/2$, we determine $\eta$ by fitting to a power law, $\left.C(r)\right|_{R_c} \propto N^{-\eta}$.
The critical exponent $\nu$ is determined by the theory's behavior
when it is perturbed away from the critical point.
Define the dimensionless distance from criticality
\beq
    t \equiv R - R_c \, .
\label{eq:scaling_variable}
\eeq
The dimensionless ratio $\xi_2/L$ has vanishing scaling dimension and obeys
\beq
\frac{\xi_2}{L} = f (tL^{1/\nu}) + a_1 L^{-\omega} + \dots
\label{eq:scaling_xi2}
\eeq
for some universal scaling function $f$~\cite{cardy_finite_size, cardy}.
The $\order{L^{-\omega}}$ correction comes from the leading irrelevant operator and $a_1$ is a non-universal constant.
Differentiating \eq{eq:scaling_xi2} with respect to $R$ brings out one power of $L^{1/\nu}$, allowing
us to fit for $\nu$ via
\beq
\ln \left.\left(\frac{d}{dR} \left(\frac{\xi_2}{L}\right)\right)\right|_{t=0} = \ln (L) / \nu + \dots \, .
\label{eq:nu_fit}
\eeq

We can also locate the critical point with \eq{eq:scaling_xi2}.
The equation implies that curves of $\xi_2/L$ versus $t$ at different $L$ intersect at $t = 0$
up to finite-size corrections.
Evaluating \eq{eq:scaling_xi2} at two different system sizes $L$ and $L'$ with fixed ratio $b = L'/L$,
expanding in the small parameter $t$, and equating the expressions gives a crossing value of
\beq
    R_{\times}(L, bL) = R_c +
    \frac{a_1}{f'(0)}\,
    \frac{1 - b^{-\omega}}{b^{1/\nu} - 1}\;
    L^{-(\omega + 1/\nu)} + \dots
\label{eq:crossing_drift}
\eeq
We fit $R_{\times}(L, bL) = R_c + a_\times L^{-p}$ with constants $a_\times$ and $p$ to determine $R_c$.
This crossing argument also applies to the Binder cumulant, but we found its convergence in $L$
to be much slower.

\section{Wavefunctions}
\label{sec:wavefunctions}

In this section, we write down an ansatz that can approximate
the ground state to arbitrary precision anywhere in the phase diagram.
We use an additive form for the log of the wavefunction:
\begin{equation}
    \Psi(\phi) = \exp\left(-\sum_{i=1}^{n} W_i(\phi)\right) \, .
\label{eq:boosted}
\end{equation}
We leave $\Psi(\phi)$ unnormalized and divide by $Z=\int d\phi |\Psi(\phi)|^2$ when computing expectation values.

The $W_i$ can be one of two types.
The first type, \textit{envelopes}, are simple functions with a handful of parameters built
to ensure correct limiting behaviors.
Envelopes guarantee that the wavefunction is normalizable at early stages of training and
is amenable to Monte Carlo sampling.
The second type, \textit{neural nets}, are neural networks~\cite{Goodfellow-et-al-2016}
that serve as universal function approximators.
Without envelopes the neural nets would need to take care of asymptotics on their own
and expend resources to reproduce known behavior.
Without neural nets, our results would only be as good as our handcrafted ans\"atze;
including them makes the results ``exact'' to the extent that the neural nets are universal.

\subsection*{Envelopes}
\label{sec:envelopes}

We use three main envelopes.
The first is a bimodal, $\mathbb Z_2$-symmetric free Gaussian envelope, one branch of which is
\begin{equation}
    W_{\text{free}}(\phi;v)
    = \frac12 \sum_p \alpha_p \,
      \bigl| \phi_p - \sqrt{N}\,v\,\delta_{p,0} \bigr|^2 \, .
\label{eq:free_envelope}
\end{equation}
We can reproduce the exact free theory ground state
by setting $v=0$ and $\alpha_p$ to the free theory frequencies.
A non-zero $v$ offsets the zero mode and matches the limiting behavior of the ground state
deep in the broken phase (see \app{app:PT}).
We symmetrize this envelope according to
\begin{equation}
    W^{\mathbb Z_2}_{\text{free}}(\phi) = - \log\!\left[
        \frac{e^{-W_{\text{free}}(\phi;v)} + e^{-W_{\text{free}}(\phi;-v)}}{2}
    \right]\, .
\label{eq:Z2_gaussian}
\end{equation}
Since $W_{\text{free}}(-\phi;v) = W_{\text{free}}(\phi;-v)$, \eq{eq:Z2_gaussian}
is exactly $\mathbb Z_2$ symmetric, and it is translation
invariant because $v$ is uniform.
We symmetrize the wavefunction and not its exponent because
symmetrizing the latter would give the geometric mean $[\Psi(\phi)\Psi(-\phi)]^{1/2}$,
which is not bimodal.
We take $\alpha_p$ trainable, by defining a shared mass parameter via \eq{eq:frequencies} and training it.
We also take $v$ to be trainable, but only when it is initially non-zero.
We initialize $v$ and the mass parameter with the self-consistent Gaussian formulas of \eq{eq:vev_renormalized}
where they have a solution, and set $v=0$ and the mass parameter to $m$ otherwise.

The second envelope is the asymptotic envelope.
When $\phi_x^2 \gg \max(|m^2|, 1)/\lambda$ for any $x$, the quartic term dominates
the Hamiltonian.
The spatial gradient term can be dropped, the Schr\"odinger equation
factorizes site by site, and the WKB approximation can be used at each site.
As is derived in \app{app:PT}, the exact ground state asymptotically approaches
$\Psi(\phi) \sim \exp(-\frac{\sqrt{2\lambda}}{3} \sum_x |\phi_x|^3)$.
Regulating the non-analyticity at $\phi = 0$ and subtracting quadratic terms gives
\begin{equation}
    W_{\text{A}}(\phi) = \frac{\sqrt{2\lambda}}{3}\sum_x
    \left[ \bigl(\phi_x^2 + B^2\bigr)^{\frac32} - B^3
           - \tfrac32\, B\, \phi_x^2 \right] \, ,
\label{eq:asymptotic_envelope}
\end{equation}
which retains the leading large-field behavior, is
smooth everywhere, and vanishes at $\phi = 0$. Expanding \eq{eq:asymptotic_envelope} at small field gives
$W_{\text{A}}(\phi) = \frac{\sqrt{2\lambda}}{8\,B}\sum_x \phi_x^4 + \order{\phi^6}$,
so the envelope is quartic rather than quadratic near the origin and does not
compete with \eq{eq:free_envelope} there.
The parameter $B$ sets the scale where the asymptotic behavior takes over,
and we take it as trainable, with $B^2$ initialized to $|m^2|/2\lambda$.

For a free theory we cannot use the asymptotic envelope in \eq{eq:asymptotic_envelope},
which is ill-defined at $\lambda=0$, and we cannot use the free Gaussian envelope in
\eq{eq:free_envelope} since that would trivially solve the problem.
Exclusively for the free theory, we use an envelope with a simple Gaussian profile
\beq
    W_{\text{local}}(\phi) = \alpha\sum_x \phi_x^2 \, .
\label{eq:local_envelope}
\eeq

\subsection*{Neural Networks}
\label{sec:universal}

\begin{figure}[t]
    \centering\includegraphics[width=0.95\linewidth]{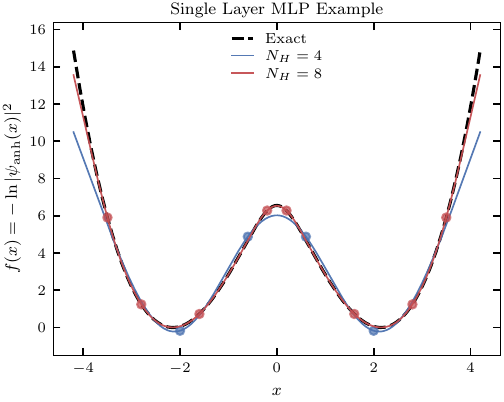}
    \caption{
        Function approximation with neural nets.
        Two multi-layer perceptrons (MLPs) are shown with either $4$ or $8$ hidden nodes, both of which
        approximate the anharmonic oscillator's ground state wavefunction.
        The circular markers show where the hidden nodes vanish, $x_k = -b_k / w_k$.
        Increasing parameters improves the approximation.
    }
    \label{fig:SLP_example}
\end{figure}

Our simplest neural net is a fully connected network called a multi-layer perceptron (MLP)~\cite{Hinton_mlps}
\begin{align}
    h^{(\ell)}_{k} &= g\!\left( \sum_{k'=1}^{N_H}
        w^{(\ell)}_{kk'}\, h^{(\ell-1)}_{k'} + b^{(\ell)}_{k} \right) \nonumber \\
    W_{\text{MLP}}(\phi) &= \sum_{k=1}^{N_H} a_k \, h^{(N_L)}_k\, .
\label{eq:mlp}
\end{align}
This network has $N_L$ layers of equal width, $N_H$ hidden nodes $h_k$ per layer, input layer
$h_x^{(0)} = \phi_x$, nonlinearity $g$, trainable weights $w_{kk'}$, biases $b_k$, and output weights $a_k$.
There is no output bias because that would only change the normalization of the wavefunction.
We use the GELU activation~\cite{Hendrycks2016} throughout
\beq
    g(x) = \frac{x}{2}\left[1 + \operatorname{erf}\left(\frac{x}{\sqrt{2}}\right)\right] \, .
    \label{eq:gelu}
\eeq
We tested other activations and the GELU performed best, but differences were small.
To build intuition, we show in \fig{fig:SLP_example} how \eq{eq:mlp} approximates a one-variable function.
The function is the log of the ground state wavefunction of an anharmonic oscillator,
$f(x) = - \ln |\psi_{\text{anh}}(x)|^2$,
with the Hamiltonian of \eq{eq:lattice_hamiltonian} and $N=1$, $m^2=-4.0$, and $\lambda=0.2$.
We use a single layer, $N_L=1$, and use $N_H=4$ or $8$ hidden nodes.
For this example, we adjust the parameters by hand rather than using
the training algorithm described below.
The MLP improves with more hidden nodes and can approximate $\psi_{\text{anh}}(x)$ well in the window plotted,
but deviates outside of it.
We will discuss the asymptotics of these approximations in more detail below.

The MLP is completely generic at this point,
as applicable to the $\phi^4$ ground state wavefunction as it is to identifying cats and dogs.
To tailor the universal approximator to our problem, we add the symmetries of the wavefunction.
The $\phi^4$ theory ground state is invariant under parity $P: \phi \to -\phi$ and translations $T_y: \phi_x \to
\phi_{x+y}$
\footnote{It is also symmetric under reflection $\phi_x \to \phi_{N-x}$ but we will not account
for this symmetry.}.
A generic MLP would have to tune its weights and biases during training to attain these symmetries.
This costs training time and reduces the number of parameters spent on unknown features of the wavefunction.
Moreover, the resulting symmetries would only be approximate to within optimization error,
so it is worth imposing these symmetries exactly.
For a finite group of symmetries $G$, averaging any approximator over the group,
\begin{equation}
    W^{G}(\phi) = \frac{1}{\abs{G}} \sum_{h \in G} W\!\left(h \cdot \phi\right) \, ,
\label{eq:group_average}
\end{equation}
produces an exactly invariant function.
Symmetrizing a universal approximator yields a universal approximator of the symmetric
functions~\cite{Yarotsky2022} and is standard for neural quantum states~\cite{Choo2018, Choo2019}.
For $\mathbb Z_2$ this costs a single extra function evaluation,
\begin{equation}
    W_{i}^{\mathbb Z_2}(\phi) = \tfrac12 \Big(W_{i}(\phi) + W_{i}(-\phi) \Big) \, .
\label{eq:mlp_z2}
\end{equation}
In the 1D example of \fig{fig:SLP_example}, $\mathbb Z_2$ symmetrization forces hidden nodes to come in pairs,
mirroring each other across the $y$-axis.
Note that we are symmetrizing the exponent, in contrast to the
wavefunction-level projection used for the envelope in \eq{eq:Z2_gaussian},
since a neural network is able to reproduce a double-peak structure with this simpler symmetrization.

\begin{figure*}[t]
  \centering
  \includegraphics[width=\textwidth]{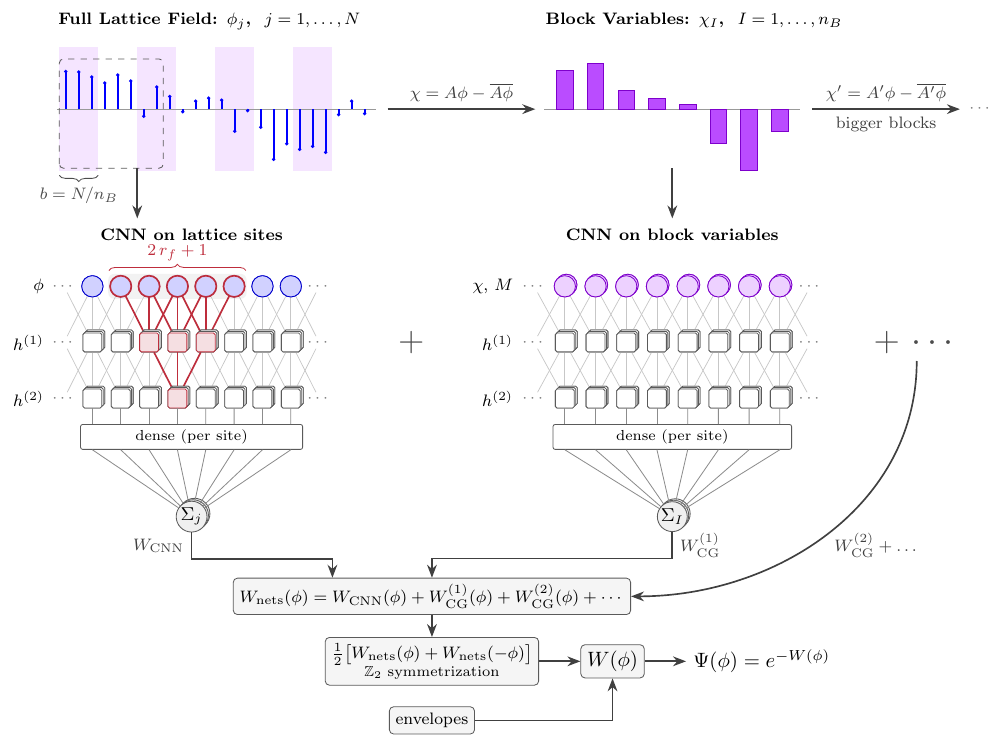}
  \caption{Main ansatz used in this work.
  The first contribution on the left is a convolutional neural net (CNN)
  that takes the lattice configuration $\phi$ directly as input and targets UV structure.
  As depicted in the red highlighted region, the receptive field $r_f$ controls the maximum distance
  at which two lattice sites can be coupled.
  The coarse-grained networks to the right target intermediate and IR structure.
  They are CNNs applied to block variables $\chi$
  in one input channel, and the mean field $M$ in another input channel.
  }
  \label{fig:rg_blocks}
\end{figure*}

Imposing translation invariance by group averaging would require $N$ function evaluations
per configuration and would not reduce the parameter count.
The efficient alternative is to build the invariance into the architecture.
We use a convolutional neural network (CNN),
\begin{align}
    h^{(\ell)}_{c,x} &= g\!\left( \sum_{c'=1}^{C_{\ell-1}} \,  \sum_{|r| \leq K}
    w^{(\ell)}_{cc',r}\, h^{(\ell-1)}_{c',x+r} + b^{(\ell)}_c \right) \nonumber \\
    W_{\text{CNN}}(\phi) &= \sum_{x=0}^{N-1} \sum_{k=1}^{N_H} a_k \,
        g\!\left( \sum_{c=1}^{C} v_{kc}\, h^{(N_L)}_{c,x} + \beta_k \right) ,
\label{eq:cnn}
\end{align}
where all site indices are periodic, $K$ is the kernel half-width,
and $C_{\ell}$ is the number of channels for layer $\ell$.
We provide two illustrations of CNNs in \fig{fig:rg_blocks}.
The input layer has a single channel, $C_0 = 1$ with $h^{(0)}_{1,x} = \phi_x$,
and the $N_L$ hidden layers have a constant number of channels, $C_\ell = C$.
The second line contains the final dense layer and the pooling layer.
The dense layer is an application of a single-layer MLP on the $C$ channels at every site $x$,
using the same weights $v_{kc}$, biases $\beta_k$, and output weights $a_k$ to maintain translation symmetry.
The convolutional layers are equivariant, $h^{(\ell)}(T_y\phi) =
T_y h^{(\ell)}(\phi)$, and the final sum over $x$ makes $W_{\text{CNN}}$ invariant.
Pooling by summation rather than averaging makes $W_{\text{CNN}}$ extensive,
$W \sim N$ for a constant field configuration.
We denote $W^{\mathbb Z_2}_{\text{CNN}}$ as the $\mathbb Z_2$ symmetrization of the CNN via \eq{eq:mlp_z2}.
In the last CNN layer, each $h^{(N_L)}_{c,x}$
depends on the field only within distance $r_f$ of site $x$, with ``receptive field''
\beq
    r_f = N_L K \, .
\label{eq:receptive_field}
\eeq
Increasing the receptive field increases the number of neighboring field variables this neural net can directly couple.

Strictly speaking, these neural nets are not universal approximators for $\phi^4$ theory.
The standard proofs are restricted to functions on compact subsets of $\mathbb{R}^N$ \cite{Leshno1993, Yarotsky2022}.
The domain of $\phi^4$ theory wavefunctions is the whole of $\mathbb{R}^N$, which is not compact.
For example, the MLPs in \fig{fig:SLP_example} fail at large values of $\phi$.
The wavefunction asymptotically approaches $\exp(-c|\phi|^3)$,
but that is impossible to reproduce with an asymptotically linear activation like the GELU.
The asymptotic envelope of \eq{eq:asymptotic_envelope} captures this leading-order decay,
but the remaining asymptotics need not be linear in the exponent.
Nevertheless, this lack of universality is only at a technical level, and not a practical issue.
The tails of the wavefunction provide exponentially small contributions to a typical observable.
Misrepresenting a tail of the form $\exp(-c|\phi|^3)$ with one of the form $\exp(-c|\phi|)$ will
generically cause no discernible difference as long as the bulk of the distribution is well approximated.
Even if we required enough precision that we needed to resolve some of the tail,
we could just increase our parameter count until more of the tail was covered and the precision was met.

Our last network is designed to address the UV curse.
Here we take inspiration from the renormalization group blocking procedure
\cite{Kadanoff1966, WilsonKogut1974, Wilson1975}.
Consider an example where we have fit the $\phi^4$ theory ground state
on a coarse $N=8$ lattice and would like to take the continuum limit.
We would need to compute observables on a finer lattice, say $N=64$, where we have adjusted
our parameters to maintain our physical system size and correlation length.
From a renormalization group perspective, we should be able to coarse-grain the finer lattice,
perhaps by partitioning it into $8$-site blocks and averaging within them,
and see the same long-distance physics as the coarse lattice up to corrections.
A wavefunction defined on the block variables will be agnostic to sub-block UV physics and will
more efficiently optimize the IR physics.
We define our coarse-grained (CG) network by:
\begin{align}
    \chi_I & = \sum_x \big(A_{Ix}\,\phi_x - \frac1{n_B}\sum_J A_{Jx}\,\phi_x \big), \nonumber \\
    h^{(0)}_{1,I} &= \chi_I / \sqrt{\av{\chi^2}_{\text{free}}}, \nonumber \\
    h^{(0)}_{2,I} &= M \sqrt{2\ell}, \nonumber \\
    W_{\text{CG}}(\phi) &= W^{\mathbb Z_2}_{\text{CNN}}\!\left(h^{(0)}_{c,I}\right),
    \label{eq:rg_blocks}
\end{align}
with $I$ a block index,
$A_{Ix}$ an $n_B \times N$ matrix,
$n_B$ the number of blocks, and
$b = N / n_B$ the number of lattice sites within a block.
We will always take $N$ to be divisible by $n_B$.
The $A$ matrix implements coarse graining by reducing from $N$ lattice variables down to
$n_B$ block variables.
We find it useful to separate the zero mode from the other Fourier modes, which is why we
subtract off the average of $\chi$ and include the magnetization $M$ as a separate input channel.
We also normalize each input channel by its standard deviation in the free theory so that both input channels are de-meaned and normalized.
In this work, we will exclusively use a momentum-space blocking procedure \cite{WilsonKogut1974},
\begin{align}
    A_{Ix} &= \frac1N
    \left[ 1 + 2 \sum_{j=1}^{n_B/2} \cos(2 \pi j \left(\frac{I \, b - x}{N}\right)) \right] \, .
\label{eq:A_FT}
\end{align}
This matrix implements a Fourier transform over all modes,
only keeps the lowest modes with $|j| \leq n_B/2$,
then performs an inverse Fourier transform onto the block sites, $x = Ib$.
For any $A$, we can no longer satisfy full translation symmetry since some translations shuffle fields between blocks,
but we can still maintain a subgroup of $n_B$ shift symmetries, corresponding to cyclic shifts of the blocks.
The CG network can be iterated: we can take blocks of blocks with repeated application of $A$.
These networks mask UV modes and facilitate training of the IR modes,
and so they constitute a key ingredient in our solution to the UV curse.

Now we can put all of these pieces together to make our final ansatz, which is depicted in \fig{fig:rg_blocks}.
Our strategy is to balance expressivity and speed.
We start with a $\mathbb Z_2$-symmetrized CNN, $W^{\mathbb Z_2}_{\text{CNN}}$, and set its receptive field small compared to the lattice size, $r_f \ll N$.
This CNN primarily represents local correlations and trains the wavefunction's UV features.
A CNN with such a small $r_f$ is particularly efficient to evaluate and train, as is explained below.
Next, we add coarse-grained networks of increasing block size, all with the same receptive field.
As the block size increases, the network trains increasingly larger scale features of the wavefunction.
The network with the largest blocks has the fewest block variables, $n_B$.
The last coarse-grained network satisfies $n_B/2 = 2 \,r_f$, so that any two independent blocks can be coupled.
The division by $2$ accounts for periodic boundary conditions.
Finally, we add free and asymptotic envelopes, leading to an additive ansatz of the form
\beq
    W = W^{\mathbb Z_2}_{\text{free}} + W_{\text A} + W^{\mathbb Z_2}_{\text{CNN}}(\phi)
    + \sum_k W^{(k)}_{\text{CG}}(\phi) \, ,
    \label{eq:production_psi}
\eeq
where $k$ indexes coarse-grained networks of increasing block size.

\subsection*{Training}
\label{sec:training}

We train an ansatz $\ket{\Psi_\theta}$ with parameters $\theta$ by minimizing its average energy
$E(\theta) \equiv \bra{\Psi_\theta} \hat H \ket{\Psi_\theta}/\langle\Psi_\theta|\Psi_\theta\rangle$
with respect to $\theta$.
The average energy can be rewritten in the field basis as
$\int d \phi |\Psi_\theta(\phi)|^2 E^{\text{loc}}_\theta(\phi) / \int d \phi |\Psi_\theta(\phi)|^2$
where we have defined the local energy
\beq
    E^{\text{loc}}_\theta(\phi)
    = \frac12 \sum_x \left[
        \frac{\partial^2 W_\theta}{\partial \phi_x^2}
        - \left(\frac{\partial W_\theta}{\partial \phi_x}\right)^{\!2}
      \right] + \sum_x V(\phi_x, \phi_{x+1}) \, .
\label{eq:local_energy}
\eeq
The potential $V$ is defined in \eq{eq:full_potential} and $W_\theta = \sum_i W_i$ in \eq{eq:boosted}.
Using a Markov chain Monte Carlo (MCMC) algorithm described below, we generate $N_s$
field configurations $\phi_j$ distributed according to
$P(\phi) = |\Psi_\theta(\phi)|^2 / \int d \phi |\Psi_\theta(\phi)|^2$ and estimate the energy by
\beq
    E(\theta) = \frac{1}{N_s}\sum_{j=1}^{N_s} E^{\text{loc}}_\theta(\phi_j) + \order{N_s^{-\frac12}} \, .
\label{eq:sampled_energy}
\eeq
Given an initial set of parameters $\theta^0$, we iterate to training step $\tau$ via
\beq
    \theta_i^{\tau+1} = \theta_i^{\tau} - \eta_\ell (F^{-1})_{ij}
    \frac{\partial{E(\theta^{\tau})}}{\partial \theta_j} \, ,
\eeq
where $F_{ij}$ is a preconditioning matrix and $\eta_\ell$ is the learning rate.
When $F$ is the identity this is just gradient descent.
Defining the gradients $O_i = \frac{\partial{W_\theta}}{\partial \theta_i}$
and their covariance $S_{ij} = \av{O_i O_j} - \av{O_i} \av{O_j}$,
then setting $F_{ij} = S_{ij} + \gamma \delta_{ij}$ implements stochastic reconfiguration \cite{Sorella1998,Sorella2001}.
The addition of $\gamma \delta_{ij}$ ensures that $F_{ij}$ is invertible.
We set $\gamma$ to $10^{-3}$ times the mean of the diagonal elements of $S$.
To compute $S$ we average over the same $N_s$ samples we used for the energy, $\phi_j$.
Namely, $S = X^\top X$ with $X_{ji} = (O_i(\phi_j) - \av{O_i})/\sqrt{N_s}$.
For large ans\"atze, $S_{ij}$ becomes too large to store in memory and too expensive to compute.
We use conjugate gradient \cite{HestenesStiefel1952} to solve for the update using only products
with $X$ and $X^\top$.
When $N_s$ is smaller than the number of parameters, we solve for the update only within
the $N_s$-dimensional sample space \cite{Chen_2024,Rende_2024}.
The gradient of the energy can be rewritten as
\beq
    \frac{\partial E(\theta)}{\partial \theta_i} = -2 \bigg\langle (E^{\text{loc}}_\theta - E(\theta))
    \, \frac{\partial W_\theta}{\partial \theta_i} \bigg\rangle
\label{eq:sampled_grad}
\eeq
and estimated with the same MCMC samples used for the average energy.
This expression avoids the mixed third-order partial derivatives of $W$ from a na\"ive differentiation
of \eq{eq:local_energy}.

All envelopes and neural nets are implemented in \texttt{JAX}~\cite{jax} and \texttt{Flax}~\cite{flax2020github}.
Together they supply neural network layers, just-in-time compilation,
automatic vectorization over Monte Carlo samples, straightforward execution on GPUs
\footnote{All calculations in this work were run on a single workstation with four
NVIDIA GeForce RTX 2080 GPUs.},
and automatic differentiation with respect to parameters and field variables.
We compute $W(\theta)$ with a forward pass and $\partial W(\theta) / \partial \theta_i$ with a backward pass.
The forward pass evaluates the network layer by layer, storing each layer's output.
The backward pass applies the chain rule through those stored outputs in reverse order
(backpropagation \cite{Hinton_mlps}), yielding every $\partial W(\theta) / \partial \theta_i$
for the cost of a few forward passes regardless of the number of parameters \cite{Baydin2018}.
The costliest part of the computation is the Laplacian of \eq{eq:local_energy}.
At early stages of training we calculate it approximately using the stochastic estimate given by
Hutchinson's method~\cite{Hutchinson01011989}.
At later stages we require greater precision and calculate it exactly by computing
Hessian-vector products $\frac{\partial^2 W_\theta}{\partial \phi_x \partial \phi_y} e_y$ along $N$ basis
directions $e_y$ and summing their diagonal elements~\cite{yao2020pyhessianneuralnetworkslens}.
This computation scales like $\order{N}$ forward passes and is our primary bottleneck.
We will discuss its efficiency further below.

We monitor convergence by computing expectation values
of our observables at a subset of training steps, $\av{O_i}_\tau$.
To estimate errors on these expectation values we perform a jackknife error analysis~\cite{efron1993introduction}
of the $N_s$ samples generated at that step.
A necessary condition for convergence is that the drift of these average observables over many steps
is smaller than their errors.
Sometimes this condition is not sufficient.
For example, the learning rate can be so small towards the end of training that the ansatz barely
changes after many steps even though it is not fully converged.
We handle this scenario by adding a second convergence criterion.
We re-run the same training loop with three different
pseudorandom number generator seeds and train until the per-seed scatter of all observables is consistent
with the estimated uncertainties.
It is important to keep track of all observables of interest when monitoring convergence, not just the energy.
Towards the end of training the wavefunction is close to the ground state:
$\ket{\Psi^\tau} = \ket{0} + \epsilon \ket{\perp}$, where $\ket{\perp}$
is the component orthogonal to the true ground state $\ket{0}$.
The energy deviates from the exact ground state energy by $\order{\epsilon^2}$
whereas an observable that does not commute with the Hamiltonian deviates by $\order{\epsilon}$.
If one is not careful at large lattices,
it is easy to see great precision for the energy while long-wavelength observables remain unconverged.

We find that training is best done in stages.
We start by training the envelopes, which have few parameters and converge quickly.
We see a dramatic drop from a large initial energy in this stage.
In the next three stages, we freeze the envelopes and train the neural nets.
We start with rough training, where we use small sample sizes, short Markov chains,
large learning rates, stochastic estimators of the Laplacian, and the Adam optimizer~\cite{KingmaBa2015}.
This stage is noisy and fast, reduces the energy significantly, and is useful for quick hyperparameter tuning.
We initialize most of the weights randomly at this stage, but zero out the weights in the final layer
so that the neural nets initially output $0$.
The neural nets start as small corrections to the wavefunction, then gradually
reshape it more significantly as training continues.
In the next stage, we proceed to fine training where we use large sample counts, a small learning rate,
long Markov chains, a precise Laplacian, and stochastic reconfiguration.
The energy becomes much more precise, its variance drops precipitously, and the IR observables
start to approach their final values.
In the final stage, the wavefunction approximates the ground state quite well, so we simply
increase the learning rate and train until all observables have converged.

\subsection*{Sampling}
\label{sec:sampling}
To compute the average energy of our wavefunction and its gradient we need to
generate samples drawn from the distribution $|\Psi(\phi)|^2$.
We use a Metropolis algorithm \cite{metropolis} with a Gaussian, mode-dependent proposal distribution
\beq
    \text{Pr}_G(\phi \to \phi') = \exp\left(-\frac1{2\delta^2} \sum_p \sigma_p |\phi_p - \phi_p'|^2\right) \, ,
    \label{eq:per_mode_metropolis}
\eeq
with $\phi_p$ defined in \eq{eq:DFT}, $\sigma_p$ mode-dependent constants, and step size $\delta \sim 0.2$,
which leads to acceptance rates of about $20\%$ to $70\%$.
We set $\sigma_p$ equal to the $\alpha_p$ values set by our envelope \eq{eq:free_envelope}.
There is an interplay between training and sampling:
sampling tells us how to update our wavefunction, and our wavefunction tells us how to sample.
The rationale for this choice is that deep in the symmetric or broken phases the wavefunction
is approximately Gaussian, and these mode-dependent updates will take large steps
in the flat IR directions and small steps in the curved UV directions.
We find that this strategy ameliorates critical slowing down at all points of the phase diagram,
but only partially.
To further increase the sampling efficiency of the most autocorrelated mode, the zero mode, after every $5$th update we
propose a constant shift $\delta_0$ to the field configuration with proposal probability
\beq
    \text{Pr}_M(\phi_x \to \phi_x + \delta_0) =
    \frac1{\sqrt{2\pi \sigma_M^2}}\exp\left(-\frac{\delta_0^2}{2 \sigma_M^2}\right) \, .
    \label{eq:mean_mode_sample}
\eeq
After tuning $\sigma_M$, we find that these samplers significantly decrease the zero mode autocorrelation time.
We point out that critical slowing down is a two-fold problem in VMC.
First, at each step of training,
critical slowing down makes it more difficult to update long-wavelength
modes and generate decorrelated samples.
Second, if long-wavelength modes are poorly sampled, the gradient update of \eq{eq:sampled_grad}
cannot fully update the IR features of the wavefunction.
A complete update of IR features can only take place over multiple training steps, so the learning
rate must be made small enough for these updates to add coherently.
In other words, when left unaddressed, there is critical slowing down of the learning rate.

We generate $\order{100}$ independent Markov chains with different pseudorandom number generator seeds
and evaluate them in parallel.
We start each chain at $\phi_x = 0$ and thermalize it for $\order{100}$ steps.
We take $\order{10}$ samples from each chain and perform $\order{10}$ decorrelation updates between measurements.
We measure autocorrelation times after the fact to ensure that enough decorrelated
samples were included in our ensemble.
After performing one step of gradient descent the wavefunction has not changed much, so we perform only
a few additional thermalization steps before taking more measurements along the chains.
At the end of training we compute our observables by freezing the wavefunction,
continuing the chains used in training,
and producing $1000$ samples per chain.

\subsection*{Efficiency Estimates}

\begin{table}[t]
\centering
\begingroup
\renewcommand{\arraystretch}{1.5}
\begin{tabular}{l|ccc}
\hline\hline
  &  Parameters  &  \;\;Laplacian FLOPs\;\;  &  Symmetries\\
\hline
$W_{\text{MLP}}^{\mathbb Z_2}$      & $\order{N_L N_H N}$         & $\order{N_L N_H N^2}$      & $\mathbb Z_2$               \\
$W_{\text{CNN}}^{\mathbb Z_2}$      & $\order{C^2 r_f}$           & $\order{C^2 N r_f^2}$ & $\mathbb Z_2 \times \mathbb Z_N$     \\
$W_{\text{CG}}$                    & $\order{C^2 r_f}$     & $\order{C^2 n_B r_f^2}$ &  $\mathbb Z_2 \times \mathbb Z_{n_B}$ \\
\hline\hline
\end{tabular}
\endgroup
\caption{
Scaling of the parameter count and floating point operations for Laplacian evaluations of each neural net.
These quantities scale with the number of layers $N_L$, hidden nodes $N_H$,
channels $C$, receptive field $r_f$, and block variables $n_B$.
All networks are symmetric under parity, but only the CNN is symmetric under all lattice translations.
}
\label{tab:components}
\end{table}

To get a sense of the number of parameters $N_\theta$ needed by each ansatz,
consider the task of approximating the free theory's ground state wavefunction.
Our ansatz needs to be able to reproduce a generic Gaussian exponent, with
a full-rank Hessian matrix, $K^{-1}_{xy}/2$, with $K_{xy}$ from \eq{eq:free_prop}.
The Hessian of a single-layer MLP
\begin{equation}
    \frac{\partial^2 W_{\text{MLP}}}{\partial \phi_x \partial \phi_y}
    = \sum_{k=1}^{N_H} a_k\, g''\!\Big( \sum_{z}
        w_{kz}\, \phi_z + b_{k} \Big)\, w_{kx} w_{ky} \, ,
\label{eq:mlp_hessian}
\end{equation}
has rank at most $N_H$, so we expect to need $N_H \gtrsim N$, and thus $N_\theta = \order{N^2}$ parameters.
Adding layers does not help, as the width of the first layer still limits the rank of the Hessian.
Quadratic scaling is clearly too steep as
there are only $N$ degrees of freedom in $K^{-1}_{xy}$ by translation symmetry.
The CNN, which is translationally symmetric, improves this scaling.

When the CNN's receptive field satisfies $2r_f < N/2$, its Hessian is banded;
$\partial^2 W_{\text{CNN}}/\partial\phi_x\partial\phi_y$ vanishes for $\abs{x-y} > 2 \, r_f$.
This Hessian is able to reproduce $K^{-1}_{xy}$ only if the receptive field covers enough of the lattice,
$2r_f \gtrsim N/2$.
The CNN has $N_\theta \sim C^2 N_L K = C^2 r_f$ parameters, so if we assume that the number of parameters in
the final dense layer is subdominant,
we find $N_\theta = \order{C^2 N}$.
If $C$ is held fixed, then this is the linear scaling that we expected.
However, the scaling of the number of floating point operations (FLOPs) per training step is steep.
The MLP requires $\order{N_\theta} = \order{N^2}$ FLOPs per forward pass while the
CNN requires $\order{N N_\theta} = \order{N r_f C^2} = \order{N^2 C^2}$ FLOPs, due to the repeated evaluations at each point in space.
The FLOP scaling of the Laplacian is even worse, since it requires $\order{N}$ forward passes.
Coarse graining improves this situation considerably.

\begin{figure*}[t]
    \centering\includegraphics[width=0.95\linewidth]{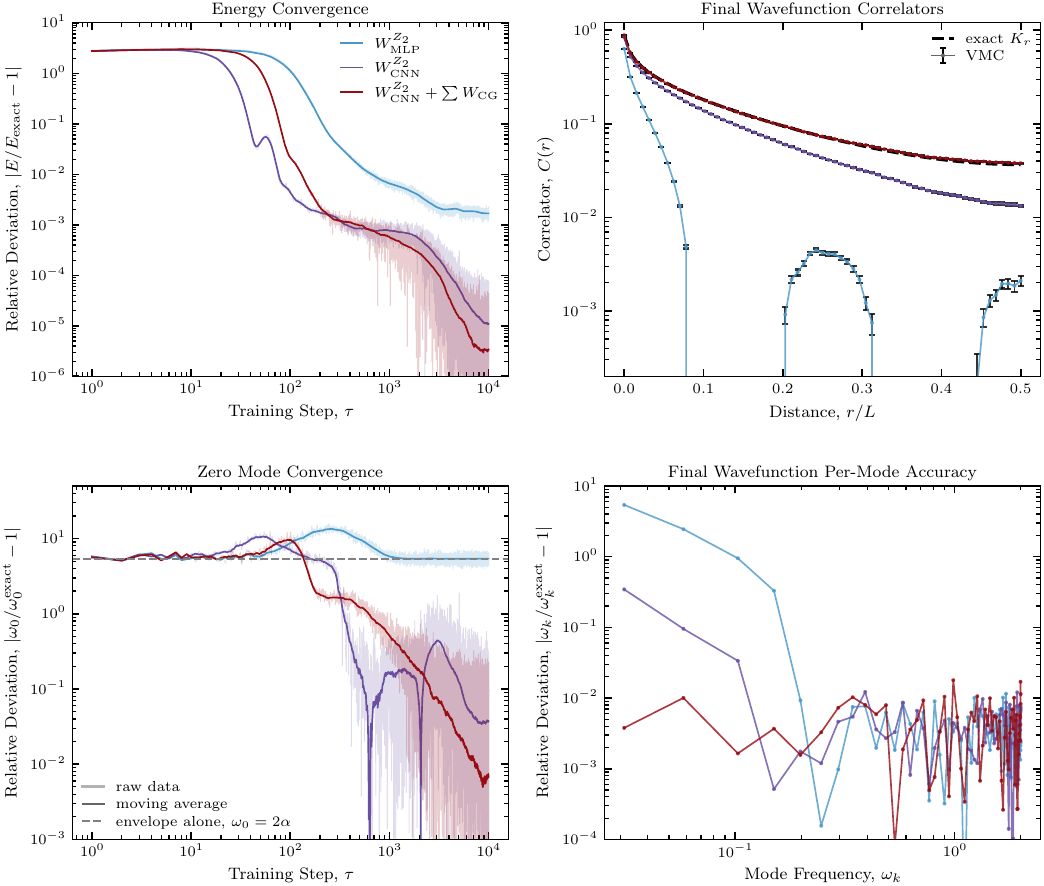}
    \caption{Comparison of ans\"atze.
    All three ans\"atze use the same envelope, sampler, and training parameters, but differ by their neural nets.
    The $\mathbb Z_2$-symmetrized MLP, CNN, and CNN plus coarse-grained networks all train the UV modes
    well and attain precise energies.
    Only the coarse-grained network trains the IR modes enough to match the correlator to within $1\%$.
    }
    \label{fig:training}
\end{figure*}

Coarse graining begins with an application of the $n_B \times N$ matrix $A$.
This is generically an $\order{n_B N}$ computation, but can be made more efficient for particular choices of $A$.
The Hessian of $W_{\text{CG}}$ is
\beq
\frac{\partial^2 W_{\text{CG}}}{\partial \phi_x \partial \phi_y} =
A_{Ix} \frac{\partial^2 W_{\text{CG}}}{\partial \chi_I \partial \chi_J} A_{Jy} \, ,
\eeq
and by cyclicity of the trace
\beq
\laplacian{W_{\text{CG}}} =
G_{IJ} \frac{\partial^2 W_{\text{CG}}}{\partial \chi_I \partial \chi_J} \, , \qquad G_{IJ} = (AA^T)_{IJ} \, .
\eeq
The matrix $G_{IJ}$ is calculated once and the remaining computations take place on a lattice of size $n_B$.
The above scaling arguments for the CNN carry through, but now $N$ is replaced by $n_B$, which is a significant speedup.

To make our ansatz in \eq{eq:production_psi} efficient,
our strategy is to limit the receptive field of our CNNs to a few lattice sites.
When $N$ is large enough, the CNN's Hessian is banded,
and so the Laplacian requires only $2r_f$ Hessian-vector products
using a graph coloring technique for sparse matrices~\cite{Gebremedhin2005}.
The Laplacian evaluation now requires $\order{C^2 N r_f^2}$ FLOPs.
We add coarse-grained networks with $n_B = 32, 16, 8$ blocks, i.e., of increasing block size $b = N/n_B$.
Each network is more efficient to compute than the last, and the total scaling of
the Laplacian of the entire ansatz is $\order{C^2 N r_f^2}$.
A summary of the network scaling estimates is in \tab{tab:components}.

\section{Results}
\label{sec:results}

\begin{figure*}[t]
    \centering\includegraphics[width=0.95\linewidth]{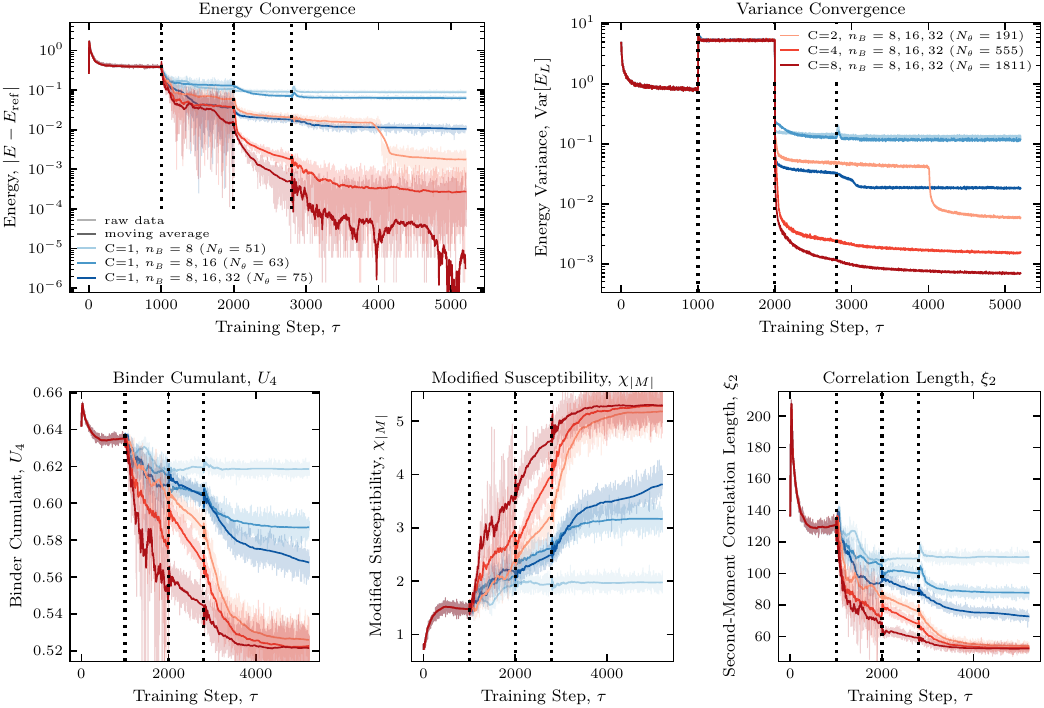}
    \caption{
    Convergence as a function of network size at an interacting point.
    We train in multiple stages, separated by the vertical dotted lines.
    Observables converge once the number of channels $C$ and the number of coarse-grained networks
    are large enough, and after enough training.
    }
    \label{fig:param_size}
\end{figure*}

\begin{figure*}[t]
\centering
\includegraphics[width=.90\linewidth]{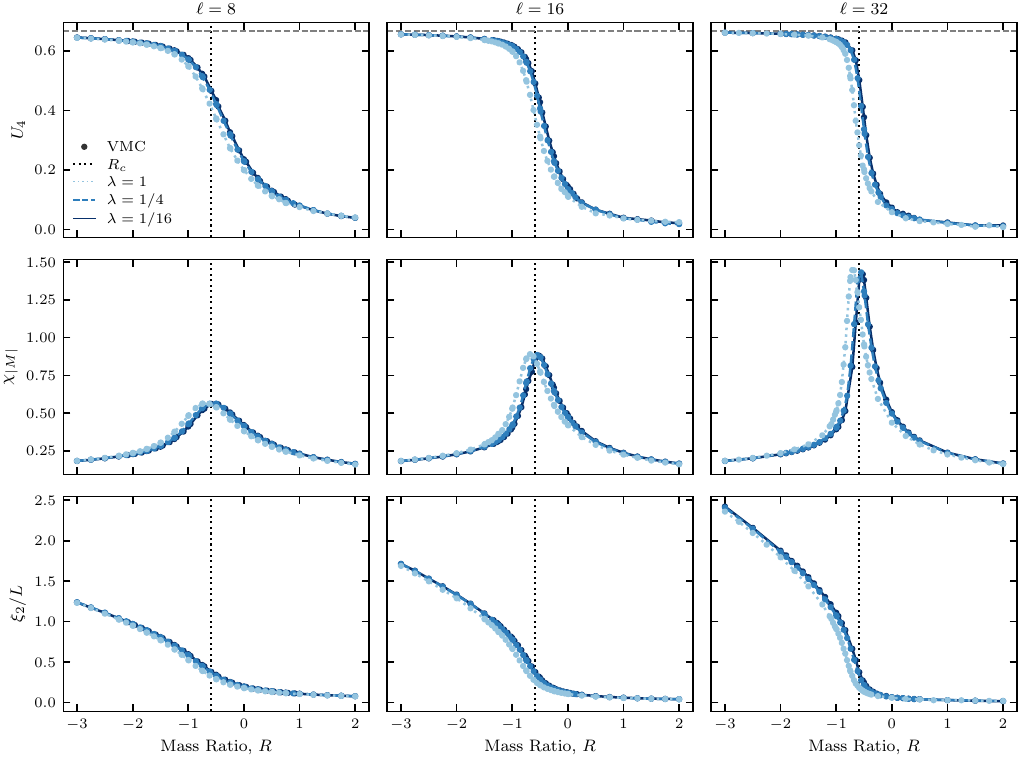}
    \caption{The Binder cumulant $U_4$, the modified susceptibility $\chi_{|M|}$,
    and the second-moment correlation length $\xi_2/L$ as functions of $R$, $\lambda$, and $\ell$.
    The statistical error bars are smaller than the marker size and
    the dotted vertical line is the continuum critical point $R_c$.
    The additive ansatz of \eq{eq:boosted} reproduces expected behavior across the $\phi^4$ theory phase diagram.
    Deep in the symmetric phase as $R\to\infty$ all three observables approach $0$.
    Deep in the broken phase as $R\to-\infty$ we have $U_4\to2/3$ (dashed horizontal line), $\chi_{|M|} \to 0$, and
    $\xi_2$ grows unboundedly with the VEV.
    As $\ell$ increases, the region between the two $U_4$ extremes narrows and the $\chi_{|M|}$ peak grows.
    As $\lambda$ decreases each observable approaches the continuum limit;
    the difference between the $\lambda=1$ and $1/4$ curves is much larger than
    that between the $\lambda=1/4$ and $1/16$ curves.
    }
    \label{fig:continuum_inf_volume_grid}
\end{figure*}

\begin{figure*}[t]
\centering
\includegraphics[width=.99\linewidth]{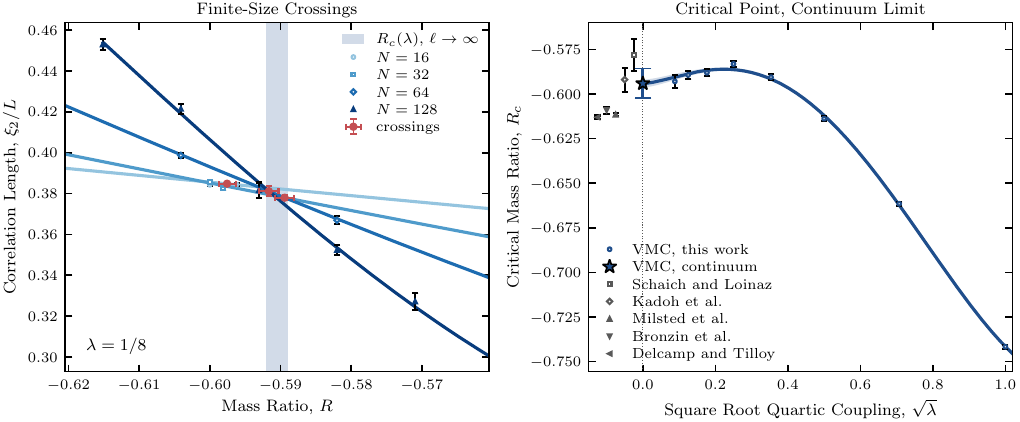}
    \caption{
        Continuum limit of the critical point.
        For each $\lambda$, we perform a finite-size analysis of intersections of $\xi_2/L$
        curves at different $\ell$, as shown in the left panel, then perform an infinite-volume extrapolation
        to determine $R_c(\lambda)$.
        In the right panel, we extrapolate $R_c(\lambda)$ to its continuum value of
        $R_c = -0.598 \pm 0.008$ at $\lambda = 0$
        and find agreement with other independent calculations to within $2\sigma$.
        The shaded region is our $1\sigma$ statistical error region.
        We have enlarged the error bars at $\lambda = 0$ to account for systematic uncertainties
        as described in the main text.
    }
    \label{fig:mc}
\end{figure*}

\subsection*{Free Theory Benchmark}
We start by comparing the efficiency of different ans\"atze by training them at a single common point of the phase diagram.
We focus on the free theory, where we can compare with analytic expressions,
and set $N=128$ and $m = 1/32$ so that the correlation length is large and the lattice is fine.
We try three different ans\"atze,
all of which use the same Gaussian envelope from \eq{eq:local_envelope} with $\alpha=0.1$.
The correlator for this envelope alone is $\av{\phi_x \phi_y} = \delta_{xy} (4 \alpha)^{-1}$
so only the neural nets can build up the required long-range correlations.
The three ans\"atze differ by their neural nets.
The first ansatz uses a $\mathbb Z_2$-symmetrized MLP,
the second a $\mathbb Z_2$-symmetrized CNN,
and the third a $\mathbb Z_2$-symmetrized CNN plus coarse-grained networks.
All runs use the same per-mode Metropolis sampler of \eq{eq:per_mode_metropolis},
with $\sigma_p$ set to the exact free frequencies $\omega_p$ of \eq{eq:frequencies},
and intersperse the constant shift proposals of \eq{eq:mean_mode_sample}.

The results are summarized in \fig{fig:training}.
In the left column, we plot the convergence of the total energy and the zero mode
as a function of training step.
In the right column, we freeze the wavefunction at the final training step
and measure the correlator, then use \eq{eq:fourier_correlator} to measure the relative deviation
of each Fourier mode from the
exact free theory Fourier frequencies.
The first neural net we try is the simplest,
a $\mathbb Z_2$-symmetrized MLP with $2$ hidden layers, each with $6N$ hidden nodes.
The total energy attains sub-percent accuracy,
but the correlator is markedly inaccurate and shows that the MLP is insufficient.
The per-mode analysis explains why.
All high-frequency modes that dominate the energy attain sub-percent accuracy,
but a handful of low-frequency modes are quite inaccurate.
In fact, the zero mode barely budges away from its initial envelope-only value of $2\alpha=0.2$.
Altogether, the MLP had a harder time flattening modes than narrowing them.

The second ansatz uses a $\mathbb Z_2$-symmetrized CNN
with $N_L=2$ layers, a kernel half-width of $K=N/8$, $C=8$ channels, and $N_H=N/2$ hidden nodes in the final layer.
This CNN has a receptive field that covers the entire lattice.
Exact translation invariance has bought us two orders of magnitude in energy accuracy, and now all modes train.
Partway through training, the zero mode passes through the correct answer,
but then overshoots it and ends at a point that is about $30\%$ off.
The correlator improves but decays too fast, with a fit to \eq{eq:free_prop}
yielding a correlation length of $23.80 \pm 0.06$ lattice units.
This is about $25\%$ lower than the correct answer of $1/m = 32$,
consistent with the error on the zero mode.

The third ansatz uses the same CNN with a kernel half-width of $K=2$, and
three additional coarse-grained networks with $n_B=8$, $16$, and $32$ blocks.
All modes attain about $1\%$ accuracy and the correlation length has increased to $32.12\pm 0.07$ lattice units,
within $1\%$ of the correct result.
On a practical note, the MLP and coarse-grained ans\"atze took a similar amount of time to train,
but the CNN took about a factor of $5$ longer since its kernel size was so large.
We emphasize that the MLP and the CNN are universal, so given enough parameters,
independent MCMC samples, and training time they would eventually converge to the correct wavefunction
and produce the correct observables.

\subsection*{Network Size Convergence}
Turning to an interacting point, we set $\lambda=1/16$, $R = -0.6$, and $N=128$,
which puts the theory in the broken phase and near the critical point.
We train $6$ different ans\"atze with a range of $N_\theta=51$ to $1811$
parameters to test convergence with network size, and we plot the results in \fig{fig:param_size}.
All ans\"atze use the same envelopes, the double-Gaussian envelope of
\eq{eq:free_envelope} and the asymptotic envelope of \eq{eq:asymptotic_envelope},
and use at least two CNNs.
The CNNs have $N_L=2$ layers and $C=1$, $2$, $4$, or $8$ channels,
with kernel half-width $K=2$ for the first CNN and $K=1$ for the coarse-grained CNNs.
The final dense layer scales with the number of channels, so that it contains $N_H = 8C$ hidden nodes.
The first CNN takes the raw $\phi$ field as input, and the second takes in $n_B=8$ block variables
with block size $b=16$.
The coarse-grained CNN's receptive field is $r_f=2$, so it can couple blocks that are a distance
of $n_B/2=4$ away from each other, which is the minimum needed with periodic boundary conditions.
We vary the number of blocks used, adding for some ans\"atze a coarse-grained network with $n_B=16$ blocks
of size $8$ and another with $n_B=32$ blocks of size $4$.
We plot the energy, variance of the energy, Binder cumulant $U_4$, modified susceptibility $\chi_{|M|}$, and second-moment correlation length $\xi_2$ as functions of training step $\tau$.
We subtract off a reference energy of $E_{\text{ref}}=72.00572$, roughly the best network's best energy,
so that we can use a log scale in our energy plot.
Each vertical dotted line marks a stage of training.
Only the envelopes are trained in the first stage while the neural nets are zeroed out, which is why all curves start out on top of each other.
The curves spread apart during the next, rough neural network training phase.
The energy variance jumps up in this stage because we use $4$ stochastic estimators for the Laplacian.
In the next, fine neural network training phase, we use the exact Laplacian and the variance drops back down.
We start with a learning rate of $\eta_\ell=0.01$, which achieves steady progress on the energy and variance, but slow progress on the other three observables.
After enough training, we boost the learning rate to $\eta_\ell=0.03$ for our final stage of training.
It is in this stage that the observables converge.
By the end of training, the smallest network is clearly wrong and shows little progress on the energy or its variance.
Adding the $n_B=16$ and $32$ coarse-grained CNNs helps, but is not enough for convergence.
We only see convergence once we add more channels.
These curves consist of an average over $3$ random seeds, and in the $C=2$ curve we see the effects of one seed escaping a local minimum at training step $\tau=4000$.
We find that increasing the size of networks decreases the rate of such trapped training runs.
Unlike the free theory, we have no exact expressions to compare against.
We stop training and stop increasing the network size when changes can no longer be resolved by the statistical error bars, as has occurred between the $C=4$ and $C=8$ networks.

\subsection*{Observables Throughout the Phase Diagram}
We now move on to explore the theory's phase diagram.
We train wavefunctions and measure observables over a wide grid of parameters.
We use \eq{eq:production_psi} for the wavefunction with coarse-grained networks of
$n_B = 8, 16, 32$ blocks, and $C=8$ and $N_L=2$ for all CNNs, with $K=2$ for the first CNN
and $K=1$ for the coarse-grained CNNs.
We always keep the $n_B=8$ network and add a finer one only if its blocks are at least $4$ sites wide,
so that it does not duplicate the first CNN.
Specifically, when $N\leq 32$ we use only $n_B=8$ blocks,
when $N=64$ we add the $n_B=16$ network,
and when $N=128$ we add the $n_B=32$ network.

In \fig{fig:continuum_inf_volume_grid} we again plot the Binder cumulant $U_4$,
the modified susceptibility $\chi_{|M|}$,
and the second-moment correlation length $\xi_2/L$
for this grid of trained wavefunctions.
The infinite-volume limit is obtained by moving from left to right and
we see the expected qualitative behavior.
As $\ell$ increases, so does the system size in physical units, and all three observables sharpen.
The region where $U_4$ interpolates between its deeply symmetric value of $0$ and deeply
broken value of $2/3$ narrows,
the $\chi_{|M|}$ peak grows,
and the kink in the $\xi_2$ curve becomes more pronounced.
Within each panel are multiple curves along the same line of constant physics.
The curves approach the continuum limit as $\lambda$ approaches zero.
A detailed comparison with exact diagonalization and matrix product state results is made in \app{app:cross_checks} at smaller lattices.

In \fig{fig:mc} we perform another scan of $\xi_2/L$
over three independent variables, $R$, $\lambda$, and $\ell$, to compute the
critical mass ratio $R_c$ in the continuum limit.
For each $\lambda$ and $\ell$ we calculate $\xi_2/L$ versus $R$ twice, once at $\ell$ and once at $2\ell$.
We can then calculate the crossing point $R_\times(\ell, 2\ell;\lambda)$ of \eq{eq:crossing_drift}.
For an initial estimate, we interpolate both curves with linear splines
and find the unique point where the two splines intersect.
We further refine $R_\times(\ell, 2\ell;\lambda)$
by fitting both curves with cubic polynomials in
\beq
    x = (R - R_\times)\,\ell
\eeq
within the range $|x| \le 2.5$ and finding their intersection points.
We fit
$R_\times(\ell, 2\ell; \lambda) = R_c(\lambda) + a_\times\,\ell^{-p}$
with one free parameter $R_c(\lambda)$ per unique value of $\lambda$.
Our best fit exponent is $p = 3.3 \pm 0.5$, which is consistent with $p=\omega + 1/\nu = 3$ for the
2D Ising universality class~\cite{ising_cft} but with large error bars since
there is a large degeneracy between $a_\times$ and $p$ in the fit.
Finally, we fit $R_c(\lambda)$ to the continuum limit polynomial of \eq{eq:continuum_polynomial}
and find $R_c=-0.597$ with a statistical error of $0.002$.

\begin{figure*}[t]
\centering
\includegraphics[width=.99\linewidth]{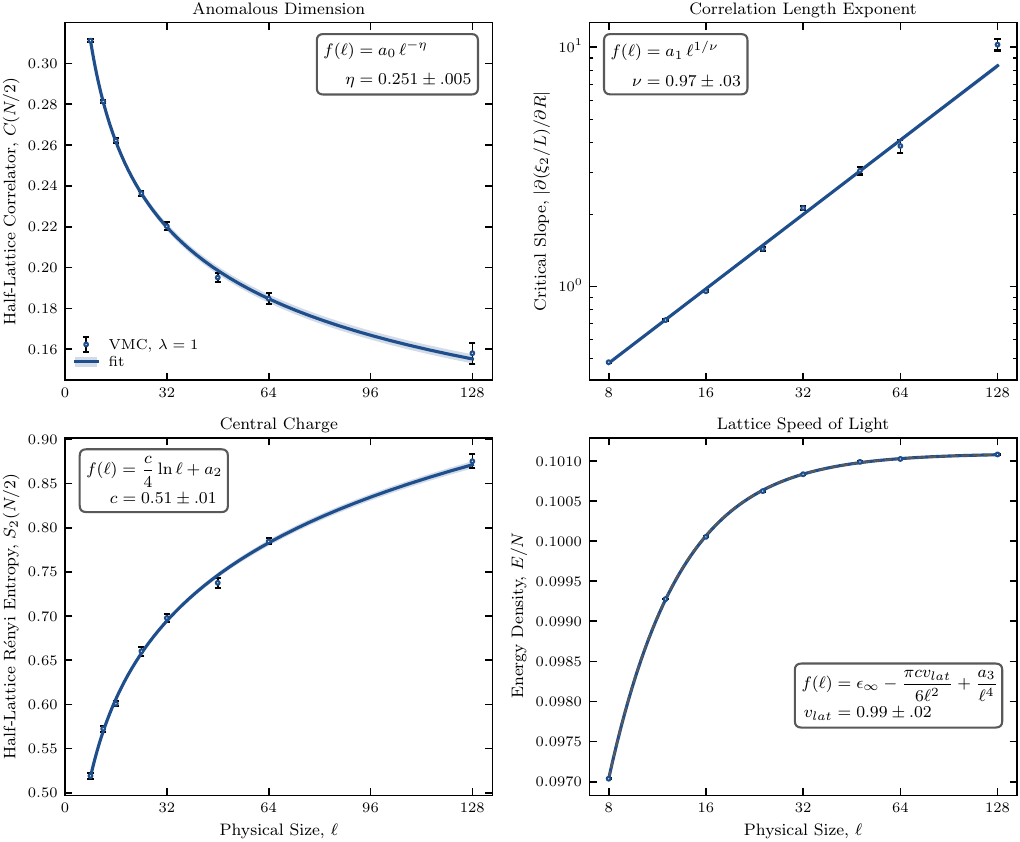}
    \caption{
    The anomalous dimension $\eta$, critical exponent $\nu$, central charge $c$,
    and lattice speed of light $v_{\text{lat}}$ fits at our coarsest lattice, $\lambda=1$.
    The exponents $\eta$ and $\nu$ and the central charge $c$ are within $1\sigma$ of their 2D Ising universality class values
    whereas the fitting parameters $a_i$ and $\epsilon_\infty$ are non-universal.
    The lattice speed of light is consistent with $1$ even at this coarse lattice spacing.
    Continuum limit fits of these quantities were consistent with constant functions of $\lambda$.
    }
    \label{fig:exponents}
\end{figure*}

The shaded region in \fig{fig:mc} represents the $1\sigma$ statistical error on our fit.
It does not include the systematic uncertainty of the choices made in the analysis, which we
estimate in \tab{tab:mc_systematics}.
The top row is our baseline and each subsequent row changes one aspect of the analysis.
In the second row we replace $\xi_2/L$ with $\langle M^2\rangle N^{\eta}$, which also has
crossings that converge to $R_c$ when $\ell \to \infty$.
We use our inferred value of $\eta = 0.251$ (see \fig{fig:exponents})
and find that $R_c$ is about $0.01$ lower with this observable.
The average $R_c$ between both observables is $-0.6015$ with a half spread of $0.005$,
which represents one contribution to the systematic uncertainty.
The next two rows apply a maximum $\lambda$ cut on the data and use a simpler
polynomial in $\lambda$ for the continuum extrapolation.
The standard deviation for these two values and the baseline, $0.005$, is our second contribution
to the systematic uncertainty.
The next two rows use different polynomial fits when determining $R_\times$ and the standard deviation
for these two values and the baseline, $0.003$, is our final contribution to the systematic uncertainty.
We explored other systematics but found that their contributions did not change the quoted total systematic error.
Adding all the uncertainties in quadrature gives a total systematic error of $\sigma_{\text{sys}} = 0.008$,
and the average central value of all the analyses is $R_c=-0.598$.

The critical point $R_c$ is a non-trivial, non-universal, non-perturbative aspect of $\phi^4$ theory,
and it has been calculated many times before via numerous different techniques.
We include in \fig{fig:mc} the 2D Euclidean lattice calculations of
Schaich and Loinaz~\cite{Schaich_2009} and Bronzin et al.~\cite{Bronzin:2018tqz},
the tensor network calculations of Kadoh et al.~\cite{TNRG_phi4_results} and Delcamp and Tilloy~\cite{Delcamp_2020},
and the matrix product state calculation of Milsted et al.~\cite{phi4_matrix_product_states}.
All points are evaluated at $\lambda=0$; we only offset them to prevent overlap.
We took care to account for factors of $4$ or $4!$ in these authors' definitions of $\lambda$ and
factors proportional to $\ln(\lambda/m^2)$ from our differing choices of renormalization scale.

\begin{table}[t]
\centering
\begin{tabular}{l|c|c|c}
    \hline\hline
Continuum Analysis Variant & $R_c$ & $\chi^2/\text{dof}$ & $\sigma_{\text{sys}}$ \\
\hline\hline
Baseline & $-0.5965$ & $1.60$ & -- \\
\hline
$\langle M^2\rangle N^{\eta}$ crossings & $-0.6064$ & $0.70$ & $0.0049$ \\
\hline
$\lambda \le 1/4$: $c_2=0$ & $-0.5922$ & $1.72$ & $0.0047$ \\
$\lambda \le 1/8$: $c_3=0$ & $-0.6015$ & $0.50$ & \\
\hline
Quadratic interpolation, $|x| \le 2$ & $-0.5931$ & $0.81$ & $0.0031$ \\
Cubic interpolation, $|x| \le 3$ & $-0.5993$ & $1.92$ & \\
\hline
\textbf{Combined} & $\mathbf{-0.5982}$ & & $\mathbf{0.0075}$ \\
\hline\hline
\end{tabular}
\caption{Systematic uncertainty on the continuum critical point.
We vary the observable used, cuts on the data, continuum polynomial forms,
and interpolating polynomials.
Rows between horizontal lines are grouped together, and $\sigma_{\text{sys}}$
is half the difference from the baseline for the first group and the standard deviation
of the group's $R_c$ values, including the baseline, for the other two.
In the final row we take the mean of the central values and add the errors in quadrature.}
\label{tab:mc_systematics}
\end{table}

Finally, in \fig{fig:exponents} we plot fits for the anomalous dimension $\eta$, the critical exponent $\nu$,
the central charge $c$, and the lattice speed of light $v_{\text{lat}}$.
We performed these calculations at multiple values of $\lambda$ and found all quantities
could be fit with a single parameter, the constant term of \eq{eq:continuum_polynomial}.
This is required for $\eta$, $\nu$, and $c$ by universality, and for $v_{\text{lat}}$ indicates that the
finite lattice corrections to the speed of light are small compared to our precision.
We display our fits for our coarsest lattice, $\lambda=1$, where it is easiest to get to
large $\ell$.
We measure observables at multiple lattice sizes right at
the critical point, $R_c(\lambda=1)$, and perform a finite-size scaling analysis.
In each panel of \fig{fig:exponents} we include the fitting functions we use from \sect{sec:fss}.
The decay of the correlator at long distances determines $\eta$,
the growth of the slope of $\xi_2/L$ determines $\nu$,
and the logarithmic growth of the entanglement entropy between two halves of the lattice determines $c$.
All three of these values are within $1\sigma$ of their 2D Ising universality class values.
Additionally, the growth of the energy density determines the product $c \, v_{\text{lat}}$, and
dividing by the previously determined value of $c$ gives a lattice speed of light value consistent with $1$.

\section{Conclusion}
\label{sec:conclusion}

We have shown that Variational Monte Carlo with Neural Quantum States is a practical tool
for scalar field theory in the Hamiltonian formulation.
We developed an additive ansatz that combines envelopes, which fixed the limits of the ansatz,
with neural nets, which ensured convergence of the ansatz.
Benchmarking against the free theory,
we saw the UV curse directly, that UV modes dominate the energy and make it difficult to
optimize the physically important IR modes.
By building in symmetries and including coarse-grained degrees of freedom in our ansatz we were
able to overcome this challenge and train all modes to $1\%$ accuracy.
Turning on the quartic coupling, we computed a collection of observables over a large grid of
parameters and explored the phase diagram deep in the symmetric phase, deep in the broken phase,
near the critical region, and in between those limits.
We took infinite-volume and continuum limits to locate the continuum
critical mass ratio, $R_c = -0.598 \pm 0.008$,
and match to the central charge and critical exponents of the 2D Ising universality class.

With the goal of scaling up to bigger systems, we prioritized making each part of the training loop efficient.
Evaluations of the ansatz, sampling of $|\Psi(\phi)|^2$, computation of gradient descent updates,
and calculations of observables all scale as powers of the volume.
The evaluation of the Laplacian of $W$ for the kinetic term in the variational energy scales the
worst, na\"ively scaling with $3$ powers of the volume when computed exactly.
We improved this scaling by reducing the receptive field of our CNNs and utilizing coarse-grained neural nets,
allowing us to reach the large lattices necessary for our analyses, and with only $\sim 2000$
parameters in our largest ansatz.
Even so, lattice size remains our main practical limitation.
Our methods worked well up to $N=128$, but by $N \sim 200$ the long-wavelength observables
took very long to converge and the results became more sensitive to multiple different hyperparameters, like
the learning rate and the Metropolis step size.

The methods in this paper can be directly generalized to higher spatial dimensions.
Moving to $2+1$D changes the convolution from one dimension to two and would
allow exploration of the 3D Ising universality class.
Adding the extra spatial dimension would be a non-trivial test of our procedure since the
UV curse would worsen and computation costs would scale with extra powers of $N$.
The case of three spatial dimensions is less appealing, since the continuum $\phi^4$ theory in
four spacetime dimensions is trivial~\cite{Aizenman_2021}.
The more interesting direction is to add internal structure to the field.
Two components give a conserved $U(1)$ charge, which we can couple to a chemical potential and study at finite density.
This is precisely the regime where Euclidean lattice Monte Carlo suffers a sign problem,
whereas the Hamiltonian approach samples the non-negative $|\Psi|^2$.
We are pursuing this direction in the next paper in this series.

\begin{acknowledgments}
    We thank Ana Garlock and Austin Mack for collaboration in early stages of this work.
    We used \texttt{numpy} \cite{numpy}, \texttt{scipy} \cite{scipy}, \texttt{matplotlib}
    \cite{matplotlib}, and \texttt{JAX} \cite{jax, jaxDeepmind}.
    P.B. acknowledges the support of the DOE under grant number DE-FG02-93ER40762.
    H.K. was supported by the DOE, Office of Science, Office of High Energy Physics (HEP),
    HEP Computing Traineeship program: Lattice Gauge Theory for HEP (under grant no. DE-SC0024053).
\end{acknowledgments}

\appendix

\section{Semi-Classics}
\label{app:PT}

When the quartic coupling $\lambda$ is much smaller than $|m^2|$, the semi-classical expansion is applicable.
To see why, restore powers of $\hbar$ and scale $\phi = \tilde{\phi} /\sqrt{\lambda}$.
Scaling the Hamiltonian in \eq{eq:lattice_hamiltonian} by another factor of $\lambda$ gives
$\lambda \, H(\phi; \hbar, m,\lambda) =  H(\tilde{\phi};\hbar\lambda, m, 1)$.
The classical limit $\hbar \to 0$ coincides with the weak-coupling limit $\lambda \to 0$,
independent of the sign of $m^2$.
The broken and symmetric phase expansions are governed by the same small parameter.

At $\hbar = 0$ the kinetic term is absent, only the potential $\mathcal V$ of \eq{eq:local_potential}
contributes to the energy, and $\phi$ becomes a classical field.
The ground state wavefunction is a linear combination of delta functions centered around
all lowest-energy minima of the potential,
$\Psi_{\text{cl}} \propto \sum_i c_i \delta(\phi - \phi_{\text{cl}}^i)$, where $c_i$ are some constants.
The minima are configurations with vanishing spatial gradients
$\phi_{\text{cl},x}^i = v_i$ and $\mathcal{V}'(v_i) = 0$, so that
\beq
    v^2_i = \begin{cases}
        0, & m^2 \ge 0 \\[4pt]
        \dfrac{-m^2}{4\lambda}, & m^2 < 0 \, .
    \end{cases}
\label{eq:vev}
\eeq
When $m^2<0$, there are two degenerate minima $v_\pm = \pm v$ with the same magnitude,
so we will drop the subscript $i$.
To leading order, $v$ is the VEV.
When $m^2 < 0$ this is a bimodal distribution, and the classical energy density of each minimum is
\beq
    E_{\text{cl}}/N = \mathcal{V}(v) =
    \begin{cases}
        0, & m^2 \ge 0 \\[4pt]
        -\frac{m^4}{16\lambda}, & m^2 < 0 \, .
    \end{cases}
\label{eq:E_cl}
\eeq
Any linear combination of the two modes has equal energy, but this is an artifact of the classical theory.
At finite $\hbar$ the delta functions acquire finite width,
the states localized around each classical vacuum overlap in their tails,
and the symmetric combination has lower energy than the anti-symmetric combination by a
gap that is exponentially small in the volume~\cite{coleman_instantons}.

To expand in $\hbar$, write $\Psi = e^{-W[\phi]/\hbar}$.
The time-independent Schr\"odinger equation
becomes
\beq
    \frac12 \sum_x \left[ \left(\frac{\partial W}{\partial \phi_x}\right)^2
    - \hbar \frac{\partial^2 W}{\partial \phi_x^2} \right]
    = V(\phi) - E \, ,
\label{eq:wkb}
\eeq
where $V$ is the full lattice potential of \eq{eq:full_potential}. At leading order in $\hbar$
\beq
    \abs{\nabla_\phi W} = \sqrt{2\left(V(\phi) - E_{\text{cl}}\right)} \, ,
\label{eq:wkb_leading}
\eeq
which fixes $W$ up to the additive constant already set by normalization.
Integrating along any path $\gamma$ in configuration space from any $\phi_{\text{cl}}^i$
to $\phi$ and applying the Cauchy--Schwarz inequality, we have
$W(\phi) - W_0 = \int_\gamma \nabla_\phi W \cdot d\phi \le
\int_\gamma \abs{\nabla_\phi W}\,\abs{d\phi}$, with equality when the tangent to
$\gamma$ is parallel to $\nabla_\phi W$.
Hence
\beq
    W(\phi) - W_0 = \min_\gamma \int_\gamma \sqrt{2\left(V(\phi) - E_{\text{cl}}\right)}\;\abs{d\phi} \, .
\label{eq:wkb_integral}
\eeq
Because the integrand is non-negative and vanishes only at the classical vacua,
the maxima of $\Psi$ remain at $\phi_{\text{cl}}^i$ at this order.
They only shift at $\order{\hbar}$, when the second term of \eq{eq:wkb} is included.
Additionally, the energy gap between the symmetric and anti-symmetric wavefunctions
is set by the integral over the path connecting the $-v$ and $+v$ extrema,
$\Delta \sim \exp(-2m_\eta v^2 N/3\hbar)$.

\begin{figure*}[t!]
\centering\includegraphics[width=0.99\linewidth]{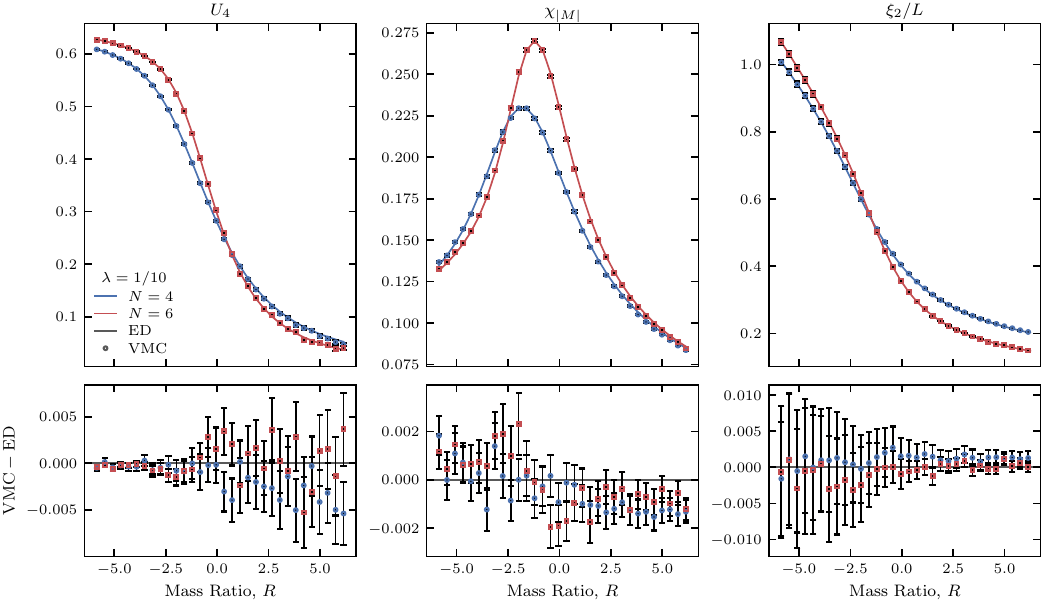}
    \caption{Exact diagonalization (solid lines) and VMC (markers) comparison on $N=4$ and $6$ lattices.
    We only include error bars on the VMC data since truncation errors are so small for ED.}
    \label{fig:ed_check}
\end{figure*}

\begin{figure*}[t!]
\centering\includegraphics[width=0.99\linewidth]{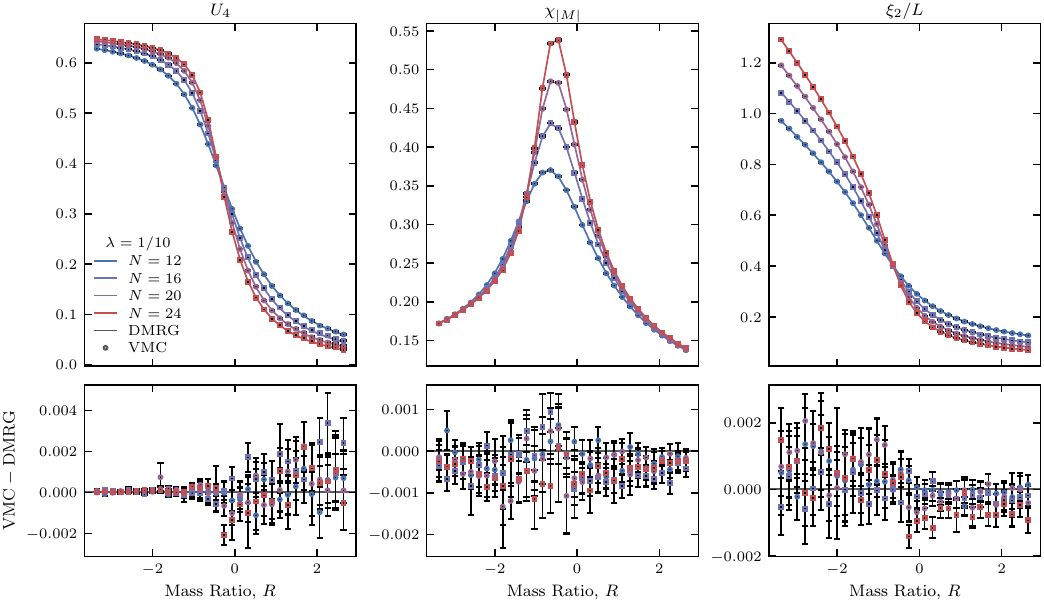}
    \caption{The DMRG (lines) and VMC (markers) calculations match on $N=12,16,20,$ and $24$ lattices.
    }
    \label{fig:mps_check}
\end{figure*}

Expanding \eq{eq:wkb_leading} to quadratic order about $\phi_x = v_i + \eta_x$,
the minimizing paths become straight lines and $W$ becomes a quadratic form,
diagonalized by the Fourier transform of \eq{eq:DFT}.
The curvature of the potential gives the mass of the excitation,
\beq
    m_\eta^2 = \mathcal{V}''(v) =
    \begin{cases}
        m^2, & m^2 \ge 0 \\[4pt]
        -2m^2, & m^2 < 0 \, .
    \end{cases}
\label{eq:m_eta}
\eeq
The uniform shift by the VEV moves only the zero mode, $\phi_{p=0} = M \sqrt N$, and the
wavefunction factorizes into
\begin{align}
    \Psi_{\text{WKB}}(\phi) = \mathcal{N} &
    \exp\left(-\frac{1}{2\hbar}\sum_{p \neq 0} \Omega_p \abs{\phi_p}^2\right) \times
    \nonumber\\
    &\sum_{s = \pm}
    \exp\left(-\frac{m_\eta N}{2\hbar}\left(M - s v\right)^2\right) \, ,
\label{eq:wkb_psi}
\end{align}
which is of the form of the envelope in \eq{eq:free_envelope} as claimed.
The frequencies $\Omega_p = \sqrt{m_\eta^2 + 4\sin^2(p/2)}$ are those
of \eq{eq:frequencies} with $m \to m_\eta$. Every
mode but the zero mode is a single Gaussian with variance $\hbar/2\Omega_p$.
When $v\neq 0$, the zero mode, and hence the magnetization, is a double Gaussian with peak separation
$2v$ and width set by $m_\eta N$.

To determine the log-divergent correction to the VEV,
we can substitute this double Gaussian wavefunction back into \eq{eq:wkb}
while keeping terms up to $\order{\hbar}$.
Another way to derive these corrections is to treat the VEV and the mass as variational parameters.
Replacing $v$ and $m_\eta$ by variational parameters $v_G$ and $m_G$ in \eq{eq:wkb_psi}, we
find that the energy is minimized when
\begin{align}
    m_G^2 &= m^2 + 12\lambda (K_{00}(m_G) + v_G^2) \nonumber \\
    v_G^2 &= v^2 - 3 K_{00}(m_G) \, .
\label{eq:vev_renormalized}
\end{align}
We see the familiar tadpole correction to the renormalized mass from \eq{eq:counterterm},
but now with corrections from the VEV.
Solving \eq{eq:vev_renormalized} self-consistently resums the chain of
tadpoles~\cite{Chang:1975kq, PhysRevD.12.1595, daisy},
and is how we initialize the double-Gaussian envelope of \eq{eq:free_envelope}.

\eq{eq:wkb_integral} also determines the wavefunction at large field values,
for all points of the phase diagram.
Once $\phi_x^2$ is large enough for the quartic term to dominate the quadratic terms,
the sites decouple and \eq{eq:wkb_integral} reduces to one integral per site,
$\frac12 (w')^2 = \mathcal{V}(\phi_x)$.
Dropping the gradient term and integrating, we have
\beq
    W_{\text{env}}(\phi) = \frac{\sqrt{2 \lambda}}{3}\sum_x
    \left(\phi_x^2 + B^2\right)^{\frac32} \, ,
    \qquad B^2 = \frac{|m^2|}{2\lambda} \, ,
\label{eq:large_phi}
\eeq
which motivates our asymptotic envelope in \eq{eq:asymptotic_envelope}.
The scale $B$ at which the envelope switches on has a simple interpretation in the broken phase;
$B^2 = 2 v^2$, so the asymptotics switch on just outside the two classical maxima.

\section{Cross Checks}
\label{app:cross_checks}

As an additional check of our VMC results, we compare against exact diagonalization (ED)
and density matrix renormalization group (DMRG) calculations.
The ED calculation is only tractable at small $N$ where the exponentially large
Hilbert space is still manageable.
Truncating the local Hilbert space at each site to its lowest $D$ states gives a
$D^N$-dimensional state space.
We extract the ground state with a Lanczos algorithm \cite{lanczos1950} so that the
$D^N \times D^N$ Hamiltonian matrix is never formed explicitly.
Rather than truncate the na\"ive harmonic-oscillator basis of raising and lowering operators
\cite{RychkovVitale2015, RychkovVitale2016},
we instead diagonalize the single-site Hamiltonian
$\hat h = \frac12 \hat\pi^2 + \left(\frac12 m^2 + 1\right)\hat\phi^2 + \lambda \hat\phi^4$.
We do so in a large auxiliary harmonic basis of $120$ states and keep only its lowest $D$ eigenstates
as the local one-site basis,
similarly to previous DMRG studies \cite{ZhangJeckelmannWhite1998, WeisseFehskeWelleinBishop2000}.
For each $N$ we solve at $D=8$, $9$, and $10$ and check that the differences between consecutive $D$s decrease.
We use the $D=10$ value as our central value and the difference between $D=9$ and $D=10$ as our error.
In \fig{fig:ed_check} we plot ED and VMC results for the Binder cumulant $U_4$,
the modified susceptibility $\chi_{|M|}$, and the second-moment correlation length $\xi_2/L$,
as well as the difference between the two sets of results.
We see that ED and VMC match to within $1\sigma$ at $N=4$ and $N=6$.

To reach larger lattices, we turn to
DMRG~\cite{White1992, White1993, Schollwoeck2011}.
DMRG is a variational method over matrix product states, where the amplitude of a
configuration is written as a product of matrices,
\beq
    \Psi(s_0, \ldots, s_{N-1}) = A^{[0]}(s_0) \, A^{[1]}(s_1) \cdots A^{[N-1]}(s_{N-1}) \, ,
\label{eq:mps}
\eeq
where $s_x$ labels the $D$ states kept at site $x$ and each $A^{[x]}(s)$ is either a $b \times b$
matrix or a row or column vector at the ends.
The bond dimension $b$ limits how strongly one part of the lattice can be correlated with the rest.
We use the same anharmonic single-site basis as in ED and periodic boundary conditions to match the VMC lattices.
In this basis the Hamiltonian of \eq{eq:lattice_hamiltonian} needs only two $D \times D$ matrices.
Writing it as $\hat H = \sum_x \hat h_x - \sum_x \hat\phi_x \hat\phi_{x+1}$,
each $\hat h_x$ is diagonal with the single-site energies, and the nearest-neighbor coupling
needs only the matrix elements $\bra{s}\hat\phi\ket{s'}$.
Starting from random matrices, DMRG minimizes the energy two neighboring sites at a time.
With every other $A^{[x]}$ held fixed, the energy is a ratio of quadratic forms in the entries of
the remaining pair, so minimizing it is a small eigenvalue problem, which we solve with
Lanczos~\cite{lanczos1950}.
The solution is a $Db \times Db$ matrix, which a singular value decomposition splits back into
two $A$'s, keeping only the $b$ largest singular values.
We then move one site over and repeat, sweeping back and forth along the lattice until the
energy changes by less than one part in $10^8$ between sweeps.
A small amount of noise added in the first few sweeps keeps them from getting stuck in a local
minimum~\cite{White2005}; after it is switched off, each step can only lower the energy.

Every observable is computed exactly rather than sampled.
Magnetization moments $\av{M^2}$ and $\av{M^4}$, and hence $U_4$,
are expectation values of polynomials in the field,
and the correlator, and hence $\xi_2$ of \eq{eq:xi_second_moment}, follows from
$\av{\hat\phi_x \hat\phi_y}$.
The one exception is $\av{|M|}$ in $\chi_{|M|}$.
Instead we compute $F(t) = \av{e^{itM}}$, where the operator factorizes into a product over sites,
and integrate
\beq
    \av{|M|} = \frac{2}{\pi} \int_0^\infty \frac{dt}{t^2} \left[1 - \mathrm{Re}\, F(t)\right] \, .
\eeq
There are two sources of error, the truncation and the finite bond dimension.
We solve at $D = 8$, $9$, and $10$, extrapolate to $D \to \infty$ with Aitken's
$\Delta^2$ method~\cite{Aitken1926}, and take the size of the shift as the truncation error.
To calculate the bond dimension error we take the difference between $b = 48$ and $b = 80$ at $D=10$.
We add the two errors in quadrature to form the total error.
In \fig{fig:mps_check} we plot the same trio of observables for VMC and DMRG and their absolute differences.
We see roughly $1\%$ agreement on $N = 12$ to $24$ lattices across both phases.

\bibliography{references}

\end{document}